\documentclass[reprint,twocolumn,aps,prb,superscriptaddress]{revtex4-2}
\usepackage[T1]{fontenc}
\usepackage[utf8]{inputenc}
\usepackage{lmodern}
\usepackage{graphicx}
\usepackage{amsmath}
\usepackage{xcolor}
\usepackage{float}
\usepackage{siunitx}
\usepackage{hyperref}
\usepackage{braket}
\usepackage{amssymb,amsmath,amsthm, array}
\usepackage{mdframed}
\usepackage{systeme,mathtools}
\usepackage{yfonts}
\usepackage{comment}
\usepackage{bm}

\DeclareUnicodeCharacter{0301}{-}

\begin{document}
\renewcommand{\vec}[1]{\mathbf{#1}}
\newcommand{\ii}{\mathrm{i}}
\def\ya#1{{\color{orange}{#1}}}

\title{Probing the Stray Fields of Magnetic Skyrmions with NV-Center Sensors}

\author{Mykhailo I. Bratchenko}
\affiliation{National Science Center "Kharkiv Institute of Physics and Technology", 61108 Kharkiv, Ukraine}

\author{Anton V. Hlushchenko}
\affiliation{National Science Center "Kharkiv Institute of Physics and Technology", 61108 Kharkiv, Ukraine}
\affiliation{Max Planck Institute of Microstructure Physics, 06120 Halle, Germany}

\author{Fernando Iemini}
\affiliation{Instituto de F\'isica, Universidade Federal Fluminense, 24210-346 Niterói, Brazil}

\author{Aleksei V. Chechkin}
\affiliation{Max Planck Institute of Microstructure Physics, 06120 Halle, Germany}
\affiliation{Faculty of Pure and Applied Mathematics, Wrocław University of Science and Technology, 50-370 Wrocław, Poland}

\author{Jaros\l{}aw W. K\l{}os }
\affiliation{ISQI, Faculty of Physics and Astronomy, Adam Mickiewicz University, 61-614 Poznań, Poland}

\author{Oleg A. Tretiakov}
\affiliation{School of Physics, The University of New South Wales, 2052 Sydney, Australia}

\author{Sunil. K. Mishra}
\affiliation{Department of Physics, Indian Institute of Technology (Banaras Hindu University) Varanasi - 221005, India}

\author{Gia Giorgadze}
\affiliation{Tbilisi State University, Vekua Institute of Applied Mathematics, Tbilisi, 0178 Georgia}

\author{Andreas Sinner}
\affiliation{Institute of Physics, University of Opole, 45-052 Opole, Poland}

\author{Levan Chotorlishvili}
\affiliation{Department of Physics and Medical Engineering, Rzesz\'ow University of Technology, 35-959 Rzesz\'ow, Poland}

\date{\today}

\begin{abstract}

We investigate the information available about the stray magnetic field of an isolated N\'eel skyrmion in the eigenstates of a nitrogen-vacancy (NV) center. Combining micromagnetic field profiles with the quantum Fisher information (QFI) of the spin-one NV Hamiltonian, we resolve the dependence on field component, sensor position, eigenstate, and sensor--film separation. Calculations for magnetic textures at $0\,\mathrm{K}$ and $100\,\mathrm{K}$ temperatures and separations between skyrmion and NV-center order of $10$--$30\,\mathrm{nm}$ reveal a pronounced distinction between longitudinal and transverse field estimation. The lowest spin eigenstate provides a comparatively uniform transverse QFI of order $10^2\,[\mathrm{T}^{-2}]$, whereas its longitudinal QFI is strongly suppressed. The two upper spin eigenstates exhibit localized longitudinal enhancements reaching approximately $10^5\,[\mathrm{T}^{-2}]$ or higher in the displayed profiles. These enhancements reflect the combined dependence on spin-transition matrix elements and energy separations, rather than the field amplitude alone. Increasing the sensor height smooths the skyrmion-related spatial structure, while the local QFI need not decrease monotonically. The $100\,\mathrm{K}$ texture modifies the detailed profiles without removing their principal state-dependent anisotropy. The results identify complementary eigenstate responses for magnetic-texture sensing and provide local precision benchmarks, conditional on eigenstate preparation and optimal readout, for selecting the sensor position and measured field component.

\end{abstract}

\maketitle

\section{Introduction}
\label{sec:intro}

Over the past two decades, the study of nitrogen-vacancy (NV) centers in diamond has emerged as a hot research topic and a promising platform for quantum information. The interest stems from NV centers' versatility as solid-state quantum sensors that combine atomic-scale spatial resolution with operation under ambient conditions \cite{Doherty2013, Rondin2014}. NV centers can be initialized and read out optically, while microwave control enables coherent manipulation with long coherence times even at room temperature. These properties enable the detection of magnetic fields at the nanotesla level and below, both in ensemble configurations and with single defects positioned nanometers from a sample surface \cite{Taylor2008, Maze2008, Balasubramanian2008}. As such, NV magnetometry now plays a key role in the broader quantum sensing program, in which quantum coherence and, ultimately, entanglement are exploited as metrological resources \cite{Degen2017}.

A natural aspect of nanoscale magnetometry is studying noncollinear spin textures in magnetic materials. Among these, magnetic skyrmions ---topologically protected whirls of magnetization stabilized by the Dzyaloshinskii--Moriya interaction --- have attracted particular attention since their theoretical prediction \cite{Bogdanov1989} and subsequent experimental discovery in chiral magnets, first through neutron scattering in MnSi \cite{Muhlbauer2009} and soon after by real-space Lorentz microscopy \cite{Yu2010}. Multiferroic materials \cite{PhysRevLett.96.067601,PhysRevB.94.104410,cheong2007multiferroics,wang2003epitaxial} can host skyrmions and topological domain walls. Because of their nanometric size, topological stability, and efficient coupling to spin currents, skyrmions are promising candidates for high-density, low-power spintronic memory and logic architectures \cite{Nagaosa2013, Fert2013,Goebel2021,Petrovic2025}. However, progress in this direction depends on the ability to quantitatively characterize individual skyrmions, e.g., their radius, helicity, polarity, and the detailed profile of the stray field they generate \cite{Tomasello2018,Kravchuk2018,Navas2019,Je2020}. Scanning NV magnetometry is uniquely suited to this task, as demonstrated by the reconstruction of room-temperature skyrmion textures in ultrathin ferromagnetic films \cite{Dovzhenko2018}, the detection of domain-wall structure and dynamics in thin-film skyrmion hosts \cite{Jenkins2019}, and the imaging of noncollinear antiferromagnetic order with a single spin sensor \cite{Gross2017,Finco2021}.

In NV-center magnetometry, the local magnetic field is inferred from its effect on microwave-driven transitions within the electronic ground-state spin triplet. Optical excitation initializes the spin and provides spin-dependent fluorescence readout: the $m_s=0$ state is brighter than the $m_s=\pm1$ states. Sweeping the microwave frequency therefore produces an optically detected magnetic resonance (ODMR) spectrum whose resonance positions encode the field. Pulsed measurements repeat a preparation--manipulation--readout sequence, whereas continuous-wave ODMR accumulates fluorescence over a specified integration time. These distinctions matter when relating the quantum Fisher information (QFI) of a chosen probe-state family to the precision of an actual measurement \cite{Rondin2014,Degen2017}.

From a metrology standpoint, the question of how well a given spin-texture parameter can be estimated from NV measurements is most naturally formulated in the language of quantum estimation theory. The quantum Fisher information (QFI) sets the ultimate precision attainable for any measurement strategy via the quantum Cram\'er--Rao bound \cite{Braunstein1994,Paris2009} and has become the standard figure of merit for assessing quantum-enhanced sensing protocols \cite{Giovannetti2011}. When several texture parameters --- for instance, skyrmion radius and domain-wall width, or position and helicity --- must be inferred simultaneously, the problem becomes one of multiparameter estimation, governed by the QFI matrix and complicated by the possible incompatibility of optimal measurements for different parameters \cite{Liu2020}. Despite the maturity of both fields, researchers have applied the QFI framework to NV magnetometry primarily to estimate a uniform field component. Meanwhile, its implications for imaging and parameter estimation of structured magnetic textures remain largely unexplored.

In this work, we investigate the fundamental limits on the precision of magnetic-field estimation using a spin-one NV center in the stray field of a Néel skyrmion. Using micromagnetic simulations, we determine the spatial distribution of the skyrmion stray field and calculate the quantum Fisher information (QFI) of the corresponding NV states. This allows us to evaluate how the ultimate precision of field estimation depends on the sensor position, the sensor–sample separation, and the magnetic configuration. We further examine the connection between the QFI of Hamiltonian eigenstates and experimentally relevant NV magnetometry by considering ODMR spectroscopy and a coherently prepared Ramsey probe. In this way, we distinguish the fundamental information-theoretic limits from the precision achievable with a specific sensing protocol.

\section{QFI formalism for NV center}
\label{sec:QFI formalism}

\begin{figure}
\centering
\includegraphics[]{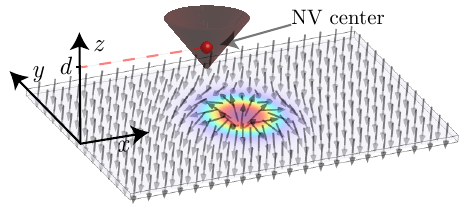}
\caption{Schematic illustration of the NV-center sensing geometry.
A magnetic film containing a Néel skyrmion lies in the $xy$ plane,
with its upper surface at $z=0$. The NV center is positioned above
the film at a distance $d$ from its surface. The coordinate axes
$(x,y,z)$ define the laboratory reference frame, and the skyrmion
generates a stray magnetic field at the NV-center position.
The schematic is not to scale.}\label{fig:schem}
\end{figure}

The sensing geometry and the coordinate system adopted throughout
this work are illustrated in Fig.~\ref{fig:schem}. We use laboratory coordinates $(x,y,z)$ with the magnetic film in the $xy$ plane and its upper surface at $z=0$. The NV center is located at $\mathbf r_{\mathrm{NV}}=(x,y,d)$, where $d$ is the distance from the active NV defect to the film surface. The field entering the spin Hamiltonian is the total field at this position,
\begin{eqnarray}\label{eq:nv_total_field}
\mathbf B(x,y,d)=\mathbf B_{\mathrm{stray}}[d,\mathbf m(x,y)]+\mathbf B_{\mathrm{bias}}.
\end{eqnarray}
Here $\mathbf B_{\mathrm{stray}}[d, \mathbf m(x,y)]$ is the stray field generated by the simulated magnetic texture of the N\'eel skyrmion $\mathbf m(x,y)$. An analytical thin-film expression for the stray field is given in Appendix~\ref{app:stray-field}. We note that while the magnetic texture on the surface of the film is two dimensional $\mathbf m (x,y)$, the stray field generated by it depends also on the third $z$ component, i.e., the distance between NV center and magnetic field $z\equiv d$.

The external Zeeman field plays the role of the bias field $\mathbf B_{\mathrm{bias}}$ and is much simpler, i.e., it is homogeneous. In a pulsed experiment, optical pumping prepares predominantly $\lvert m_s=0\rangle$. The microwave control then prepares the desired probe, after which the signal is encoded and the spin is optically read out. The sequence is repeated $N$ times at each scan position. In continuous-wave ODMR, optical and microwave driving act continuously, and the statistical resource is the fluorescence integration time $\mathcal T$~\cite{Degen2017}. We distinguish both procedures from the ideal independent copies of a field-dependent eigenstate assumed in the eigenstate-QFI calculation.

For the numerical eigenstate benchmarks presented here, we adopt idealized aligned geometry. Details of the idealized aligned geometry are discussed separately in Appendix~\ref{app:geometry}. The results for the more conventional (100) oriented geometry are presented in Section V.  No external bias field is included in these benchmarks. We consider the Schr\"odinger equation written for the Hamiltonian of the NV-center $\hat H_{\mathrm{NV}}$:
\begin{eqnarray}\label{Schrodinger equation}
\hat H_{\mathrm{NV}}\ket{\psi_k}=\mathcal E_k\ket{\psi_k},
\end{eqnarray}
Neglecting nuclear hyperfine structure, we describe the electronic ground-state spin triplet by~ \cite{PhysRevB.85.205203}
\begin{eqnarray}\label{Hamiltonian 1}
&&\hat H_{\mathrm{NV}}=D\left[\hat S_{z}^{\,2}-\frac{S(S+1)}{3}\hat I\right]+E\left(\hat S_{x}^{\,2}-\hat S_{y}^{\,2}\right)\nonumber\\
&&+g_e\mu_B\sum_{i=x,y,z}B_i\hat S_i,
 \qquad S=1.
\end{eqnarray}
The spin-one matrices are dimensionless, with $\hat S_{z}\lvert m_s\rangle=m_s\lvert m_s\rangle$, and $D$ and $E$ have energy units. The axial zero-field splitting has the reference scale $D/h\simeq2.87\,\mathrm{GHz}$. The transverse coefficient $E$ describes symmetry breaking by the local electric environment; its principal axes define $x$ and $y$. Typical values of $|E|/h$ range from sub-megahertz to several megahertz, depending on the defect environment~\cite{Rondin2014}. The Zeeman coefficient is $g_e\mu_B$, where $g_e\simeq2$ and $\mu_B\simeq9.274\times10^{-24}\,\mathrm{J\,T^{-1}}$. We retain the transverse splitting symbolically rather than taking the axial limit in the general formulas. We distinguish the energy-per-field coefficient $\gamma=g_e\mu_B$ from the frequency-per-field coefficient $\gamma_e=g_e\mu_B/h\simeq28\,\mathrm{GHz\,T^{-1}}$ and its angular-frequency counterpart $\gamma_\omega=g_e\mu_B/\hbar=2\pi\gamma_e$. The identity term in Eq.~\eqref{Hamiltonian 1} fixes the energy origin and does not affect transition frequencies, eigenvectors or their QFI. The eigenvalues of the system and eigenstates are presented in the Appendix~\ref{app:eigenvalues-eigenstates}.

The spectroscopic observables follow from energy differences of the same Hamiltonian. For an allowed microwave transition between eigenstates $\lvert\psi_a\rangle$ and $\lvert\psi_b\rangle$, the resonance frequency is $f_{ab}=|\mathcal E_a-\mathcal E_b|/h$; the microwave polarization and spin-transition matrix element determine whether that transition is driven. In the axial limit, with negligible transverse-field mixing and $E=0$, the transitions from $\lvert0\rangle$ have frequencies
\begin{eqnarray} \label{eq:nv_odmr}
f_\pm=\frac{D}{h}\pm\gamma_e B_{\mathrm{NV}},\qquad
 |B_{\mathrm{NV}}|=\frac{|f_+-f_-|}{2\gamma_e},
\end{eqnarray}
provided both $m_s=\pm1$ levels lie above $m_s=0$. The splitting alone determines the magnitude of the axial projection; its sign requires branch calibration or a known bias field. Once the sign is established, the texture-generated projection is obtained by subtracting $\mathbf n_{\mathrm{NV}}\cdot\mathbf B_{\mathrm{bias}}$. If $B_{x'}^{\mathrm{NV}}=B_{y'}^{\mathrm{NV}}=0$ but $E$ is retained, the two transition frequencies instead read
\begin{eqnarray} \label{eq:nv_strain_odmr}
f_{\mathrm{upper/lower}}=\frac{D}{h}\pm\sqrt{(\gamma_e B_{\mathrm{NV}})^2+(E/h)^2},
\end{eqnarray}
as long as $\lvert0\rangle$ remains the lowest state. The response near zero axial field is then nonlinear. When transverse-field mixing is appreciable, the full eigenvalues must be used. Under green optical excitation, typically at $532\,\mathrm{nm}$, the microwave-induced population redistribution changes the fluorescence. Its frequency dependence reveals the resonances; a raw photon count without a calibrated measurement model is not itself a magnetic-field estimate~\cite{Rondin2014}.

Our numerical QFI concerns the family of density matrices:
\begin{eqnarray} \label{eq:nv_eigenstate_family}
\rho_k(\mathbf B)=\lvert\psi_k(\mathbf B)\rangle\langle\psi_k(\mathbf B)\rvert,
\end{eqnarray}
where $\lvert\psi_k(\mathbf B)\rangle$ is a nondegenerate eigenstate of $\hat H_{\mathrm{NV}}$. For each component-resolved benchmark, one field component is the unknown local parameter and the other components, the orientation and the splitting parameters are assumed known. The labels $k=2$ and $k=0,1$ denote the lowest and the two upper \emph{spin} eigenstates within the same electronic ground-state triplet. These calculations assume access to independently prepared copies of the selected field-dependent eigenstate. One possible realization is initialization and microwave population transfer in a control-dominated reference Hamiltonian, followed by adiabatic continuation of a selected nondegenerate branch to the sensing Hamiltonian. The control schedule must be specified independently of the unknown field within the local estimation interval, and a finite gap must remain open. Preparation errors, the time required for adiabatic following, and the measurement needed to extract the information must be assessed before interpreting the maps as experimental performance. The distinction from dynamical sensing is essential. In the purely axial limit, each fixed $\lvert m_s\rangle$ eigenstate acquires only a global phase under free evolution, so its state carries zero QFI for the axial field. Nonzero eigenstate QFI in the general Hamiltonian results from changes of the eigenvector caused by transverse mixing. For an exactly prepared eigenstate, subsequent evolution under that same static Hamiltonian does not add information through its global phase. A Ramsey superposition, by contrast, encodes the field in a measurable relative phase.

For a nondegenerate eigenstate $|\psi_k\rangle$, the quantum Fisher information (QFI) with respect to the magnetic-field component $B_\alpha$, ($\alpha=x,y,z$) is
\begin{eqnarray}\label{QFI NV 1}
F^{(k)}_{B_\alpha}=4\left[\langle \partial_{B_\alpha}\psi_k|\partial_{B_\alpha}\psi_k\rangle
-\left|\langle \partial_{B_\alpha}\psi_k|\psi_k\rangle\right|^2\right].
\end{eqnarray}

Because the estimated field is expressed in tesla, $F_{B_\alpha}^{(k)}$ has units $\mathrm{T^{-2}}$, and $1/\sqrt{N F_{B_\alpha}^{(k)}}$ has units of magnetic field. The eigenvector derivative we evaluate locally in a gauge $\langle\psi_k|\partial_{B_\alpha}\psi_k\rangle=0$. The QFI itself is gauge invariant. For an NV-frame component, $\partial_{B_i}\hat H_{\mathrm{NV}}=\gamma\hat S_i$. If instead $B_\alpha^{\mathrm{lab}}$ is varied at fixed values of the other laboratory components, the correct derivative is
\begin{eqnarray} \label{eq:nv_rotated_generator}
 \partial_{B_\alpha^{\mathrm{lab}}}\hat H_{\mathrm{NV}}
 =\gamma\hat G_\alpha,\qquad
 \hat G_\alpha=\sum_{i=x',y',z'}R_{i\alpha}\hat S_i.
\end{eqnarray}
Accordingly, the field QFI matrices obey
\begin{eqnarray} \label{eq:nv_qfi_rotation}
 \mathbf F_{\mathrm{lab}}^{(k)}=R^{\mathsf T}
 \mathbf F_{\mathrm{NV}}^{(k)}R.
\end{eqnarray}
The matrix on the right must be evaluated at the rotated local field. A projection of the field is linear, but its QFI is a quadratic form involving the full matrix; diagonal QFI curves alone are generally insufficient to obtain a tilted-axis response. These separate single-parameter bounds also do not establish simultaneous attainability when several field components are unknown~\cite{Paris2009}. Eqs.(\ref{eq:nv_rotated_generator}), (\ref{eq:nv_qfi_rotation}) we present for the sake of the general discussion and future perspective. We note again that in our case, the rotation matrix is identity matrix $R=\mathcal{I}_3$ .

To evaluate parametric derivatives of the wave function with respect to the stray magnetic field we exploit the perturbation theory:
\begin{eqnarray}\label{QFI NV 2}
\partial_{B_\alpha}|\psi_k\rangle=\sum_{m\neq k}|\psi_m\rangle\frac{\langle \psi_m|\partial_{B_\alpha}H_{\rm NV}|\psi_k\rangle}{\mathcal E_k-\mathcal E_m}.
\end{eqnarray}
Taking into account the equation
\begin{eqnarray}\label{QFI NV 3}
\frac{\partial H_{\rm NV}}{\partial B_\alpha}=g_e\mu_B S_\alpha=\gamma S_\alpha,
\end{eqnarray}
for the QFI we deduce the following result
\begin{eqnarray}\label{QFI NV 4}
F^{(k)}_{B_\alpha}=4\gamma^2\sum_{m\neq k}\frac{\left|\langle \psi_m|S_\alpha|\psi_k\rangle\right|^2}{(\mathcal E_k-\mathcal E_m)^2}.
\end{eqnarray}
Since the constant shift in the term $\mathcal E_k-\mathcal E_m$ cancels (see Appendix~\ref{app:eigenvalues-eigenstates}), we rewrite Eq.(\ref{QFI NV 4}) in the simpler form
\begin{eqnarray}\label{QFI NV 5}
F^{(k)}_{B_\alpha}=4\gamma^2\sum_{m\neq k}\frac{\left|\langle \psi_m|S_\alpha|\psi_k\rangle\right|^2}{ (\lambda_k-\lambda_m)^2}.
\end{eqnarray}

For $N$ independent copies of the specified eigenstate family, the single-parameter quantum Cram\'er--Rao bound for a locally unbiased estimator $\widehat B_\alpha$ is
\begin{eqnarray} \label{quantum Fisher information}
 \operatorname{Var}(\widehat B_\alpha)
 \geq\frac{1}{N F_{B_\alpha}^{(k)}},\qquad
 \Delta B_\alpha\geq\frac{1}{\sqrt{N F_{B_\alpha}^{(k)}}}.
\end{eqnarray}
Here $N$ counts preparations and measurements at one scan position. The eigenstate QFI has no interrogation-time argument. If a physical preparation and readout cycle has duration $\tau_{\mathrm{cyc}}$, then $N\simeq\mathcal T/\tau_{\mathrm{cyc}}$ for a total acquisition time $\mathcal T$, including initialization and readout overheads.

For a specified measurement with outcome probabilities $p_j(B_\alpha)$, the accessible classical Fisher information per cycle is
\begin{eqnarray} \label{eq:nv_classical_bound}
&& F_{\mathrm{cl}}=\sum_{j:p_j>0}\frac{(\partial_{B_\alpha}p_j)^2}{p_j}\leq F_Q,\\
&&\operatorname{Var}(\widehat B_\alpha)\geq\frac{1}{N F_{\mathrm{cl}}}\geq\frac{1}{N F_Q}.\nonumber
\end{eqnarray}
The comparison applies to the same probe-state family and encoding protocol~\cite{Paris2009}. Thus, we report per-copy quantum precision benchmarks.

We analyze the connection between the magnetic texture, its stray field, and the field dependence of the NV eigenstates. The calculations use a $100\times100\,\mathrm{nm}^{2}$ magnetic layer, with a skyrmion center near the coordinates $(x_0,y_0)=(50\rm nm,50\rm nm)$. The sensor height. i.e., the distance between NV-center and ferromagnetic thin film is $d=10$, $20$, or $30\,\mathrm{nm}$. The skyrmion's stray magnetic field and QFI profiles are sampled along cuts at $y-y_0=0$, $-10$, and $-20\,\mathrm{nm}$. We retain the eigenstate labels used in the figures: $\ket{\psi_2}$ is the ground state of the spin Hamiltonian, while $\ket{\psi_0}$ and $\ket{\psi_1}$ are the two upper spin eigenstates. The detailed information about the eigenstates is given in the Appendix~\ref{app:eigenvalues-eigenstates}. The temperature labels specify the magnetic textures at different temperatures $T$: $\bm m(x, y, T)$, entering the stray-field calculation $\mathbf B\left[ \bm m(x, y, T)\right] $. The subsequent QFI calculation is performed for individual pure NV eigenstates; it therefore isolates the effect of the temperature-dependent magnetic configuration on the sensor's eigenstate response.\vspace{0.5cm}\\

Using the \texttt{mumax+}~\cite{Moreels2026} micromagnetic simulation software, we calculated the stray field components at varying vertical distances (10, 20, 30 nm) from the magnetic layer with the Néel skyrmion at its center. The layer size in the calculations is $100\,\text{nm} \times 100\,\text{nm} \times 1\,\text{nm}$, spatial grid stepsize is $0.5\,\text{nm}$. For each distance, we calculate the Quantum Fisher Information (QFI) spatial maps (Eq.~\ref{QFI NV 5}). We evaluated two temperature settings: $0\,\text{K}$ and $100\,\text{K}$. The $x$-profiles of the stray fields and their quantum-limited sensitivity metrics are presented in the figures below. More simulation details given in Appendix~\ref{app:SimulationDetails}.

\section{Ordinary single-quantum Ramsey limit}

In nitrogen-vacancy (NV) magnetometry, single-quantum Ramsey limit is associated with a conventional Ramsey sequence that uses a single microwave transition, e.g.
$\ket{m_s=0}\longleftrightarrow\ket{m_s=+1}$ or $\ket{m_s=0}\longleftrightarrow\ket{m_s=-1}$. For an axial field, with $E=0$ (we note that $E$ is a small parameter, $E\ll D$) or negligible mixing of the addressed
$\ket{0}\leftrightarrow\ket{+1}$ transition, one prepares $\ket{\psi_{\rm in}}=(\ket{0}+\ket{+1})/\sqrt2$ using an optical initialization pulse followed by a microwave $\pi/2$ pulse. This can be shown directly. Indeed let us first consider a field along the NV axis, $B_x=B_y=0$, and set $E=0$ exactly. All field components in these two subsections refer to the NV frame. The anisotropy barrier $D$ is a large parameter and magnetic field $B_z$ is the external driving parameter. In the ordered basis
$\{\ket{+1},\ket{0},\ket{-1}\}$,
\begin{eqnarray}\label{ramseyx:Hax}
H_{\rm ax}=
\begin{pmatrix}
D/3+\gamma B_z&0&0\\
0&-2D/3&0\\
0&0&D/3-\gamma B_z
\end{pmatrix}.
\end{eqnarray}
The energy difference of the selected transition $\ket{0}\leftrightarrow\ket{+1}$ reads
\begin{eqnarray}\label{ramseyx:gap}
&&\mathcal E_{+1}-\mathcal E_0=D+\gamma B_z,\\
&&\omega_{+0}(B_z)=\frac{D+\gamma B_z}{\hbar}.\nonumber
\end{eqnarray}
Optical pumping initializes $\ket{0}$. A resonant microwave $\pi/2$ pulse prepares a coherent superposition. For example, in the logical basis $(\ket{0},\ket{+1})$, choose
\begin{eqnarray}\label{ramseyx:prepSQ}
&&R_y(\vartheta)=
\begin{pmatrix}
\cos(\vartheta/2)&-\sin(\vartheta/2)\\
\sin(\vartheta/2)&\cos(\vartheta/2)
\end{pmatrix},\\
&& R_y(\pi/2)\ket{0}
=\ket{\psi_{\rm in}}
=\frac{\ket{0}+\ket{+1}}{\sqrt2}.\nonumber
\end{eqnarray}

Free evolution for a specified time $t$ gives, up to a global phase,
\begin{eqnarray}\label{zeroE}
&&\ket{\psi_{\rm R}(B_z,t)}=\frac{\ket{0}+\exp[-\ii(D+\gamma B_z)t/\hbar]\ket{+1}}{\sqrt2},\nonumber\\
&& F_{B_z}^{\rm R}(t)=\left(\frac{\gamma t}{\hbar}\right)^2.
\end{eqnarray}
A second $\pi/2$ pulse converts the relative phase to a bright-state population. In a binary readout model with calibrated visibility
$\mathcal V(t)$, this probability is
\begin{eqnarray}\label{eq.23}
p_0=\frac{1+\mathcal V(t)\cos\Phi}{2},\qquad
\Phi=\frac{(D+\gamma B_z)t}{\hbar}-\varphi_{\rm mw}.
\end{eqnarray}
Here $\varphi_{\rm mw}$ is a known phase. For locally field-independent visibility, the classical Fisher information is
\begin{eqnarray}
F_{\rm cl}^{\rm R}=
\frac{\mathcal V(t)^2\sin^2\Phi}{1-\mathcal V(t)^2\cos^2\Phi}
\left(\frac{\gamma t}{\hbar}\right)^2
\xrightarrow{\Phi=\pi/2}
\mathcal V(t)^2\left(\frac{\gamma t}{\hbar}\right)^2.
\label{nvsol:ramseyCFI}
\end{eqnarray}
The operating phase is fixed using a local reference estimate. Ideal readout gives $F_{\rm cl}^{\rm R}=F_{B_z}^{\rm R}$ at quadrature. For example, the ideal value at $t=1\,\mu\mathrm{s}$ is $F_{B_z}^{\rm R}\simeq3.1\times10^{10}\,\mathrm{T^{-2}}$, i. e., a theoretical reference value.

At finite $E>0$ and $B_x=B_y=0$, we define
\begin{eqnarray}
&&\ket{s}=\frac{\ket{+1}+\ket{-1}}{\sqrt2},\nonumber\\
&&\ket{a}=\frac{\ket{+1}-\ket{-1}}{\sqrt2}\\
&& b=\gamma B_z,\quad r=\sqrt{E^2+b^2}.\nonumber
\end{eqnarray}
In the $\{\ket{+1},\ket{-1}\}$ subspace, $H_{\pm}=D I_2/3+E\sigma_x+b\sigma_z$. We initialize $\ket{0}$ and apply a calibrated coherent pulse to prepare the fixed input $\ket{s}$ independently of the small unknown $B_z$. An $x$-polarized microwave field couples $\ket{0}$ to $\ket{s}$. The ideal preparation neglects signal evolution during the pulse.
This is a double-quantum coherence between $m_s=+1$ and $m_s=-1$. After free evolution, we deduce
\begin{eqnarray}\label{nvsol:dqstate}
&&\ket{\psi_{\rm DQ}(B_z,t)}=\left[\cos\left(\frac{rt}{\hbar}\right)-\ii\frac{E}{r}\sin\left(\frac{rt}{\hbar}\right)\right]\ket{s}-\nonumber\\
&&\ii\frac{b}{r}\sin\left(\frac{rt}{\hbar}\right)\ket{a},
\end{eqnarray}
where the common phase due to $D/3$ has been omitted. Taking the derivative before setting $B_z=0$ yields
\begin{eqnarray}\label{nvsol:dqQFI}
&&\left.\partial_{B_z}\ket{\psi_{\rm DQ}}\right|_{0}=-\ii\frac{\gamma}{E}\sin\left(\frac{Et}{\hbar}\right)\ket{a},\\
&&F_{B_z}^{\rm DQ}(0,t)=\frac{4\gamma^2}{E^2}\sin^2\left(\frac{Et}{\hbar}\right).\nonumber
\end{eqnarray}
In the limit $E\to0$ at fixed $t$, this becomes $4(\gamma t/\hbar)^2$, the ideal double-quantum Ramsey result. Measure the bare-state population $p_+=|\langle+1|\psi_{\rm DQ}\rangle|^2$ through the state mapping specified above
\begin{eqnarray}
&&p_+(B_z,t)=\frac12+\frac{Eb}{r^2}\sin^2\left(\frac{rt}{\hbar}\right),\\
&& F_{\rm cl}^{\rm DQ}(0,t)=\frac{4\gamma^2}{E^2}\sin^4\left(\frac{Et}{\hbar}\right).\nonumber
\label{nonzeroE}
\end{eqnarray}
At the first maximum,
\begin{eqnarray}
&&F_{\rm cl}^{\rm DQ}(0,t_*)=F_{B_z}^{\rm DQ}(0,t_*)=\frac{4\gamma^2}{E^2}\nonumber\\
&&t_*=\frac{\pi\hbar}{2E}=\frac{1}{4(E/h)}.
\label{nvsol:dqpeak}
\end{eqnarray}
For illustration only, $E/h=1\,\mathrm{MHz}$ gives $t_*=0.25\,\mu\mathrm{s}$ and an ideal per-cycle information $3.14\times10^9\,\mathrm{T^{-2}}$.  For more mathematical details we refer to the Appendix~\ref{app:free-evolution-qfi}.

We note that the contrast between Eqs.~(\ref{zeroE}) and (\ref{nonzeroE}) has a straightforward interpretation. The periodicity of the wave function in time is not the relevant property: the QFI measures how strongly the field imprints a local phase on the probe, i.e., how much states evolved under slightly different $B_z$ differ at the same time $t$. This phase is written in the eigenbasis of $\hat S_z$ and can be read out, e.g., by a Ramsey sequence. For $E=0$, the field term commutes with the rest of the Hamiltonian, so the $\hat S_z$ basis is stationary and the phase increments acquired at different times add constructively. The phase difference between neighbouring fields grows linearly, and the QFI grows as $t^2$, just as the frequency resolution of any oscillator improves with observation time. For $E>0$, the transverse term couples $|{+1}\rangle$ and $|{-1}\rangle$. At a rate set by $E$, it rotates the imprinted phase into a population imbalance and then back with a reversed sign. Increments acquired at different times therefore add with a rotating weight. They accumulate constructively only for $t\lesssim\hbar/E$, and they cancel completely after a full rotation, $t=\pi\hbar/E$, as in a built-in spin echo. Accordingly, $F^{\rm DQ}_{B_z}/[4(\gamma t/\hbar)^2]=\mathrm{sinc}^2(Et/\hbar)$, the squared time average of this rotating weight. This behaviour is specific to the zero-bias point, where the eigenbasis $\{|s\rangle,|a\rangle\}$ is maximally misaligned with the $\hat S_z$ basis.

\begin{figure*}
\centering
\includegraphics[width=16cm]{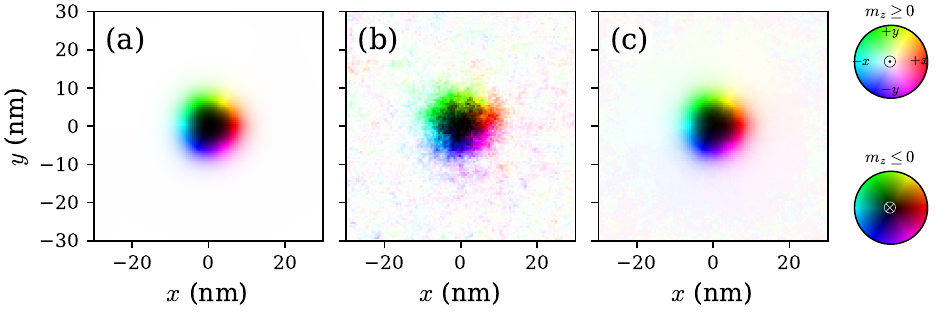}
\caption{Spatial magnetization maps $\mathbf{m}(x, y)$ of a Néel skyrmion averaged along the $z$ axis  at (a) $T$ = 0~K, (b) a single stochastic realization at $T$ = 100~K, and (c) the ensemble average over 100 independent realizations at $T$ = 100~K. Color denotes the in-plane direction and lightness encodes the out-of-plane component $m_{z}$, as shown in the color wheels. To eliminate boundary effects, additional stray fields associated with edge distortions, we consider skyrmions allocated in the center of the film. The boundary effects are beyond the scope of the present study. }\label{fig:1}
\end{figure*}





\begin{figure*}
\centering
\includegraphics[width=16cm]{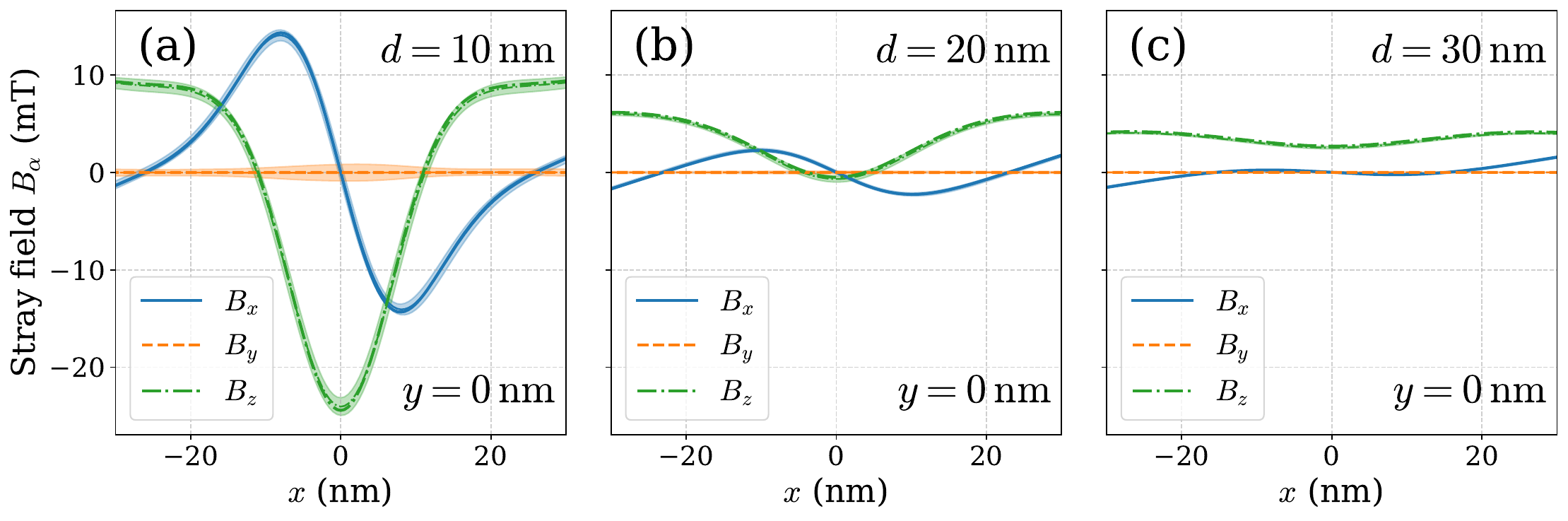}
\includegraphics[width=16cm]{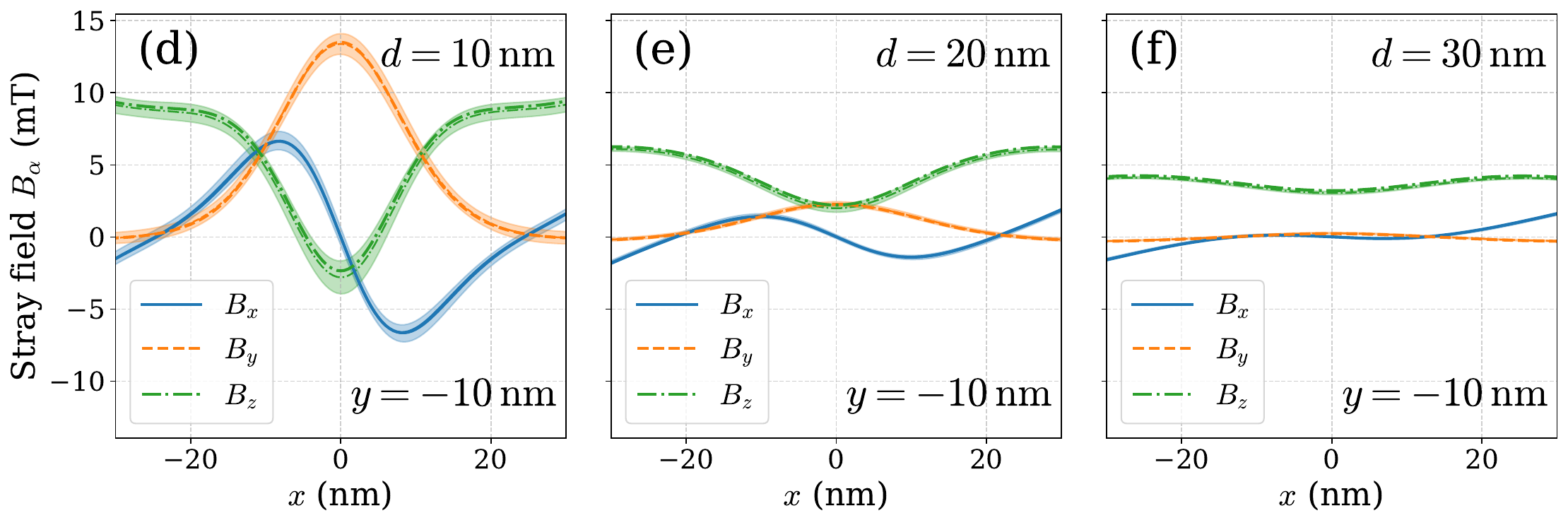}
\includegraphics[width=16cm]{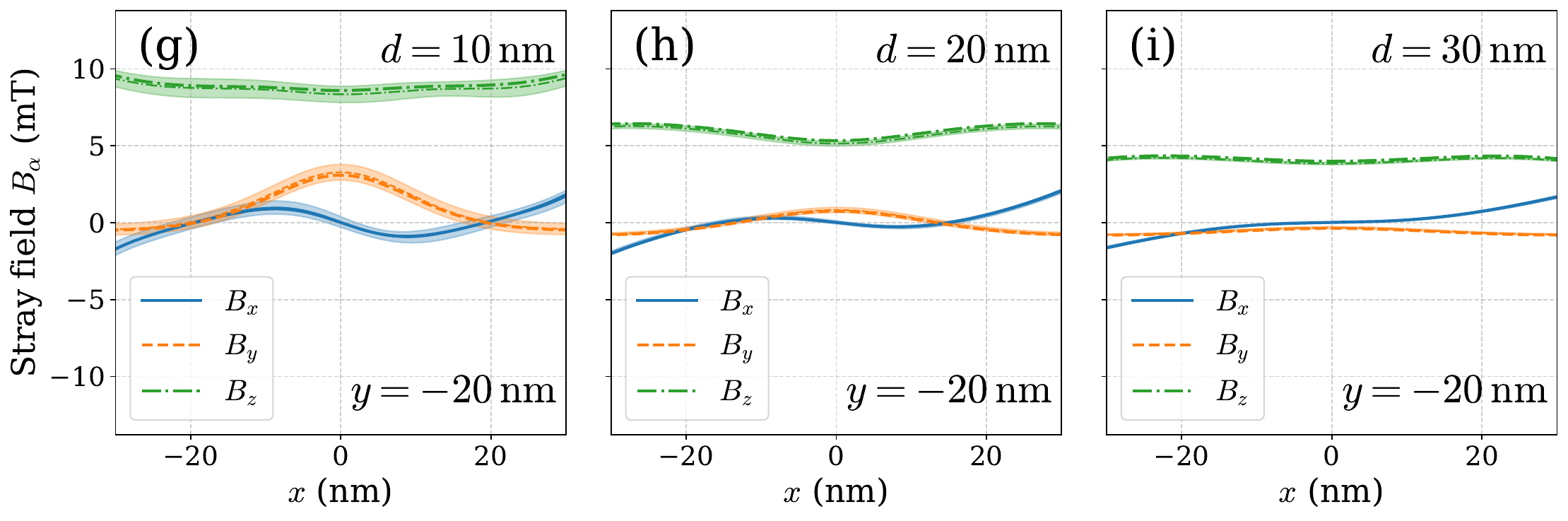}
\caption{The different profiles of the skyrmion stray-field components $B_\alpha(x,y)$, $\alpha=x,y,z$, plotted as a function of the $x$ coordinate for fixed $y$ values of 0, -10, and -20~nm. Solid lines correspond to $T$ = 0~K; thin lines and shaded areas represent the mean and standard deviation across houndred realizations at 100~K.}\label{fig:2}
\end{figure*}


\begin{figure*}
\centering
\includegraphics[width=16cm]{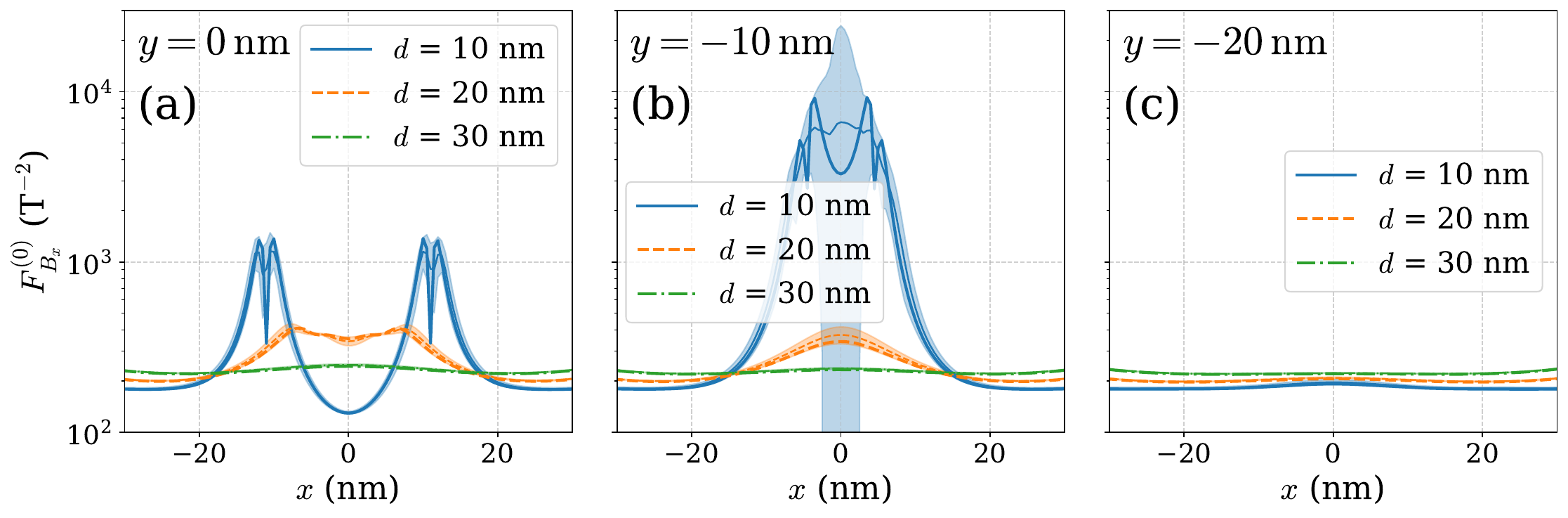}
\includegraphics[width=16cm]{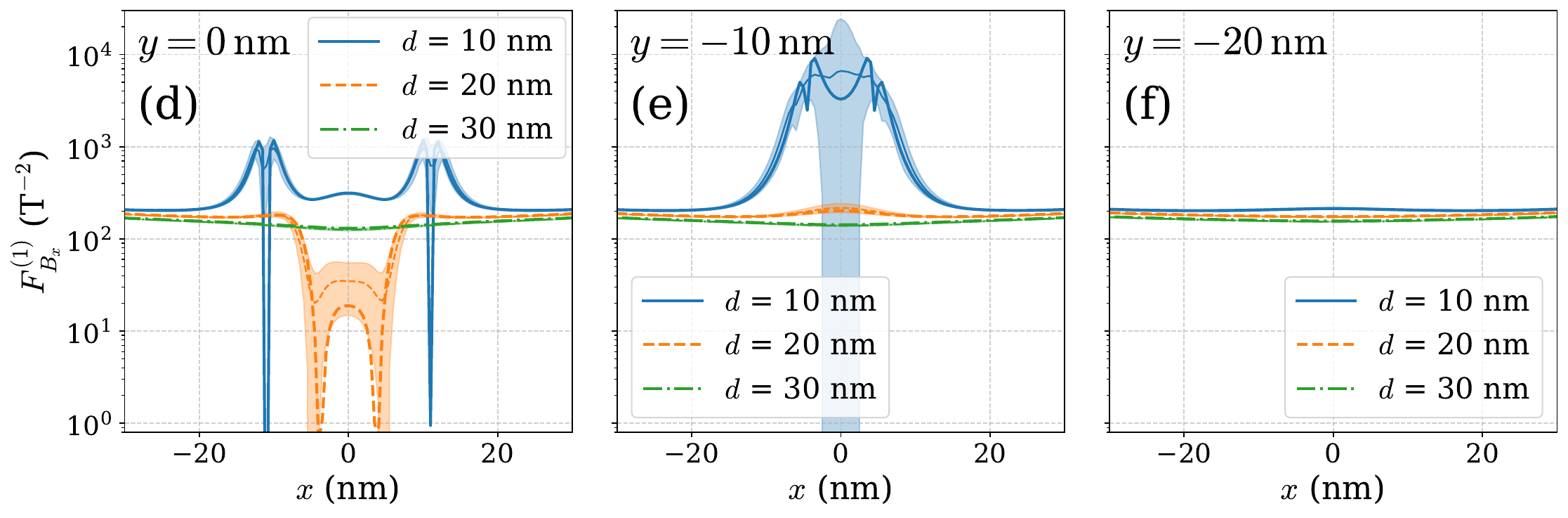}
\includegraphics[width=16cm]{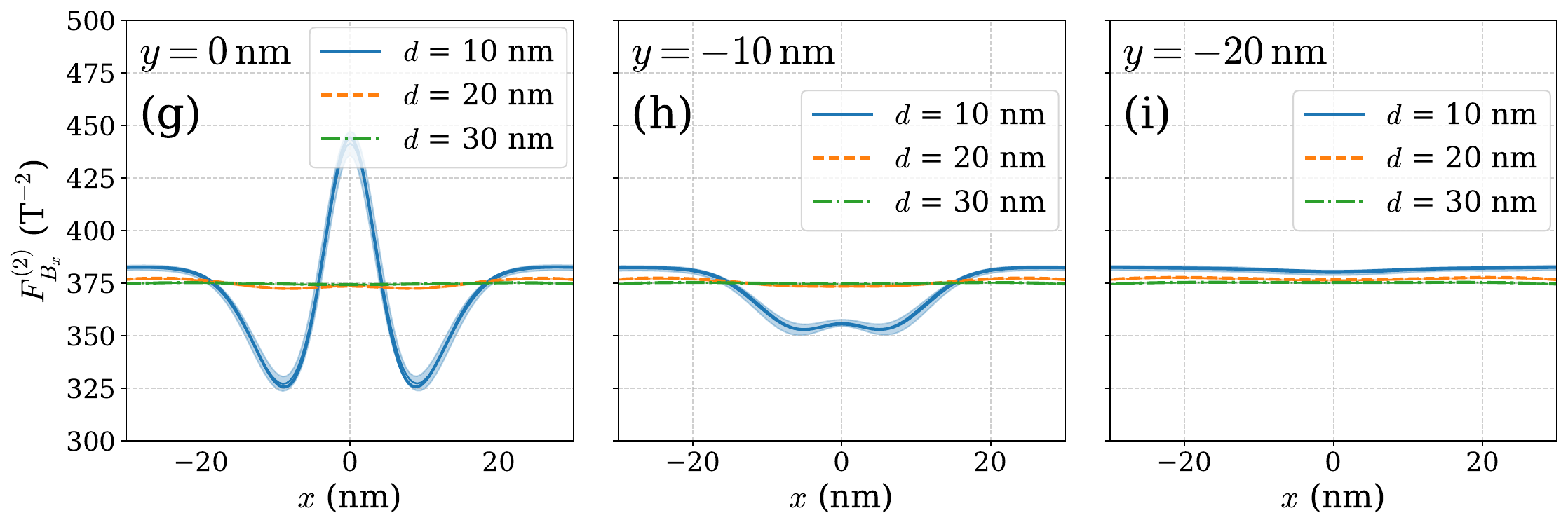}
\caption{The $x$-profiles of the QFI $F^{(k)}_{B_x}$, for the measurements done on the magnetic stray field components $B_x(x,y)$, for the fixed vales of the $y$ coordinate: $y$ = 0, -10 and -20~nm.  Solid lines correspond to $T$ = 0~K; thin lines and shaded areas represent the mean and standard deviation across houndred realizations at 100~K. Three different eigenstates $k=0,1,2$, i.e., $\ket{\psi_0}$, $\ket{\psi_1}$, $\ket{\psi_2}$ are considered.}\label{fig:3}
\end{figure*}




\begin{figure*}
\centering
\includegraphics[width=16cm]{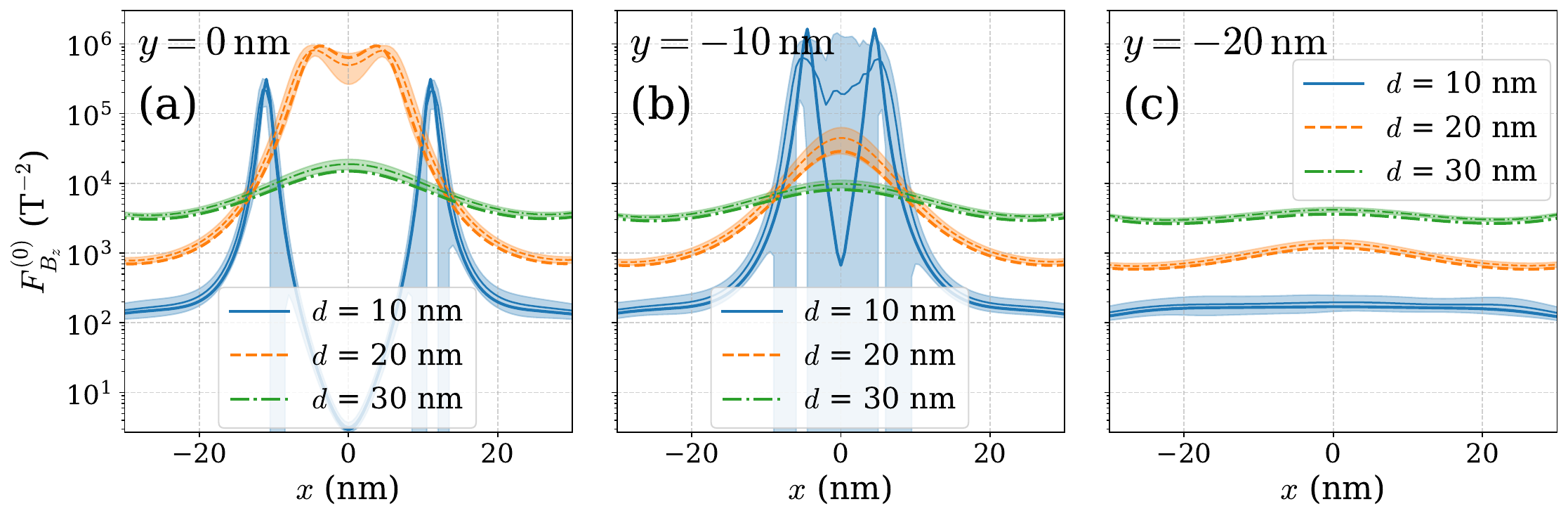}
\includegraphics[width=16cm]{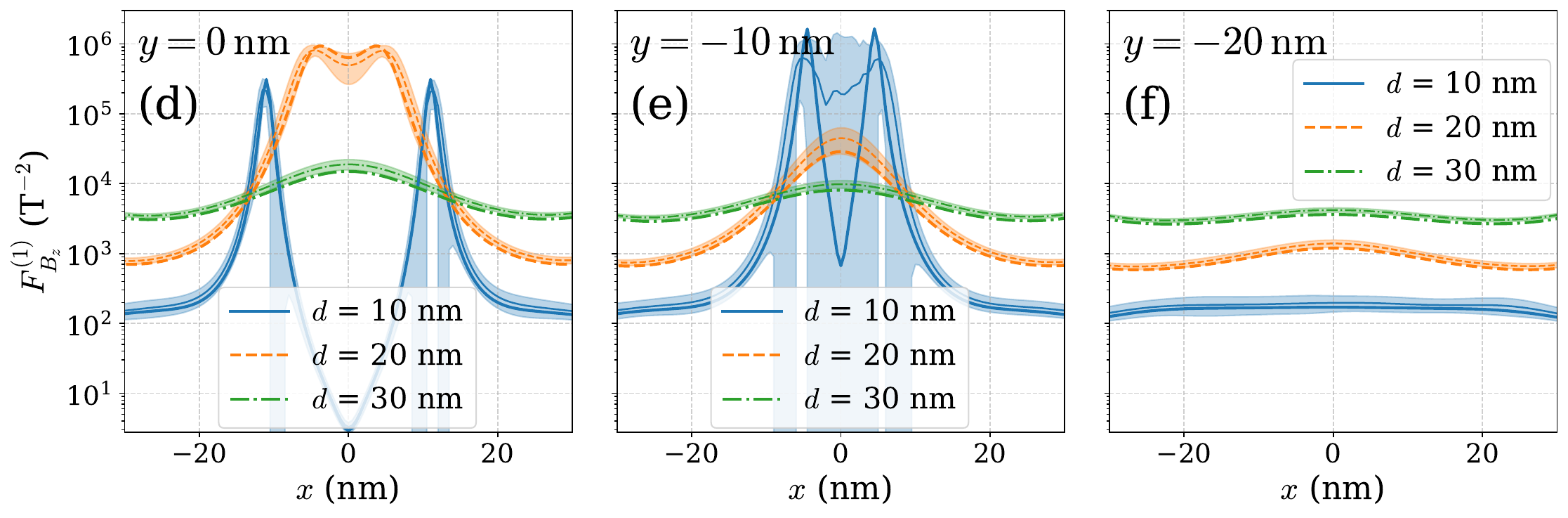}
\includegraphics[width=16cm]{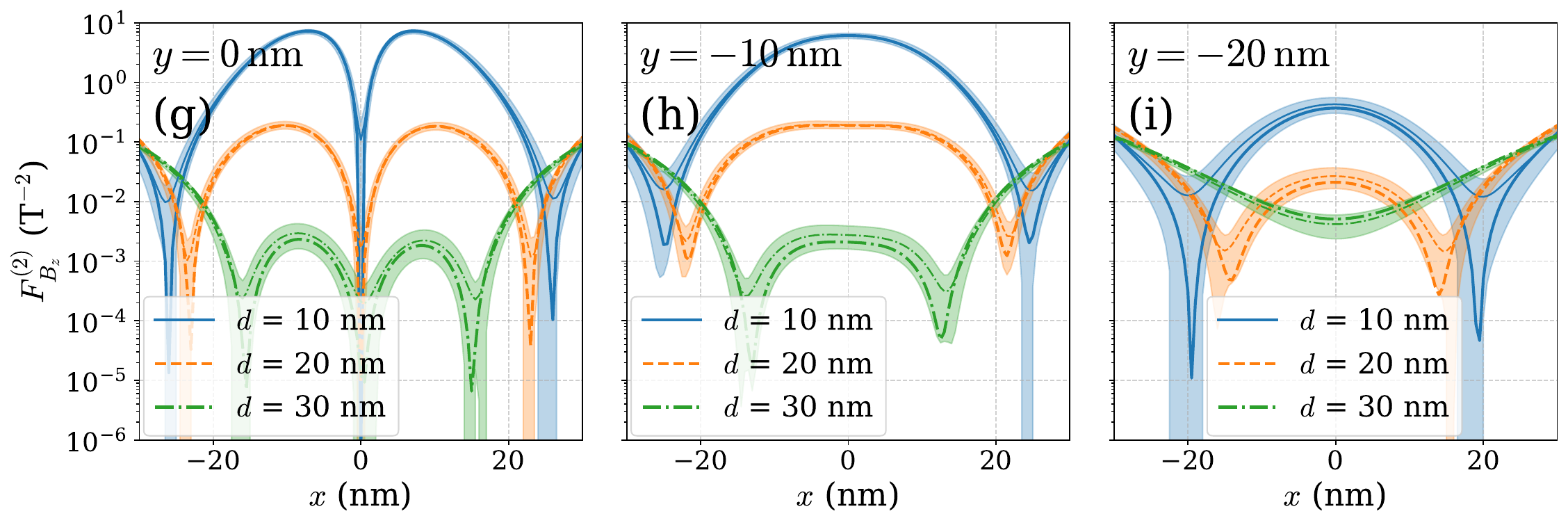}
\caption{The $x$-profiles of the QFI $F^{(k)}_{B_z}$, for the measurements done on the magnetic stray field components $B_z(x,y)$, for the fixed vales of the $y$ coordinate: $y$ = 0, -10 and -20~nm.  Solid lines correspond to $T$ = 0~K; thin lines and shaded areas represent the mean and standard deviation across hundred realizations at 100~K. Three different eigenstates $k=0,1,2$, i.e., $\ket{\psi_0}$, $\ket{\psi_1}$, $\ket{\psi_2}$ are considered.}\label{fig:4}
\end{figure*}

\begin{figure*}
\centering
\includegraphics[width=16cm]{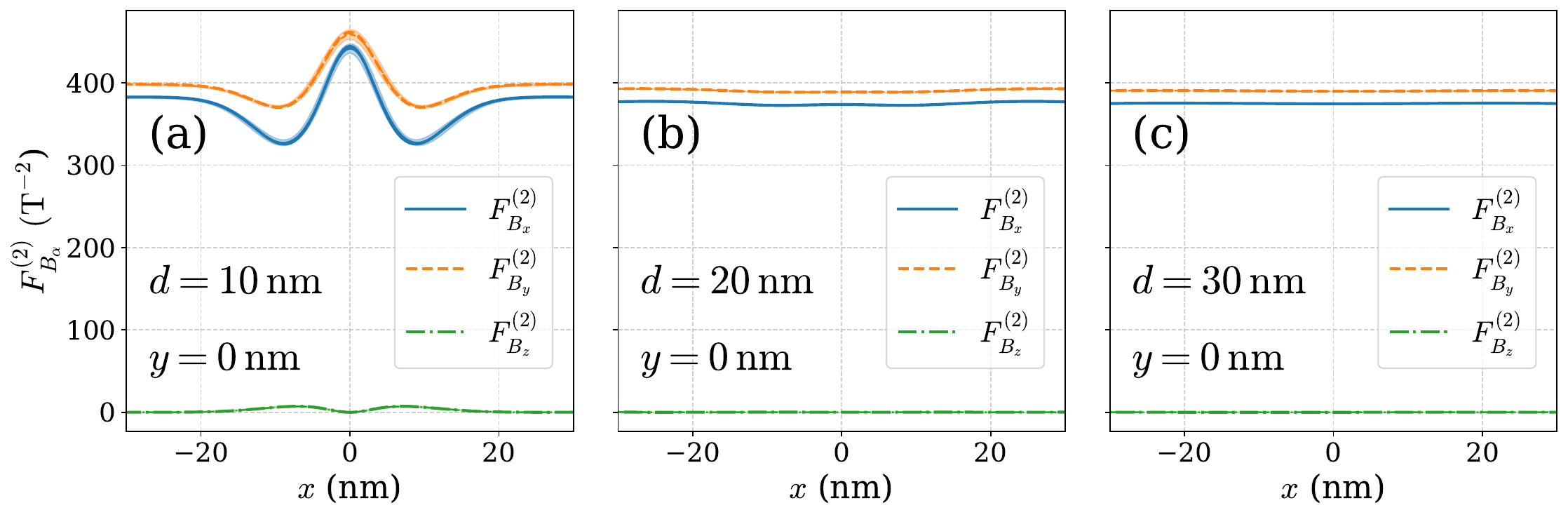}
\includegraphics[width=16cm]{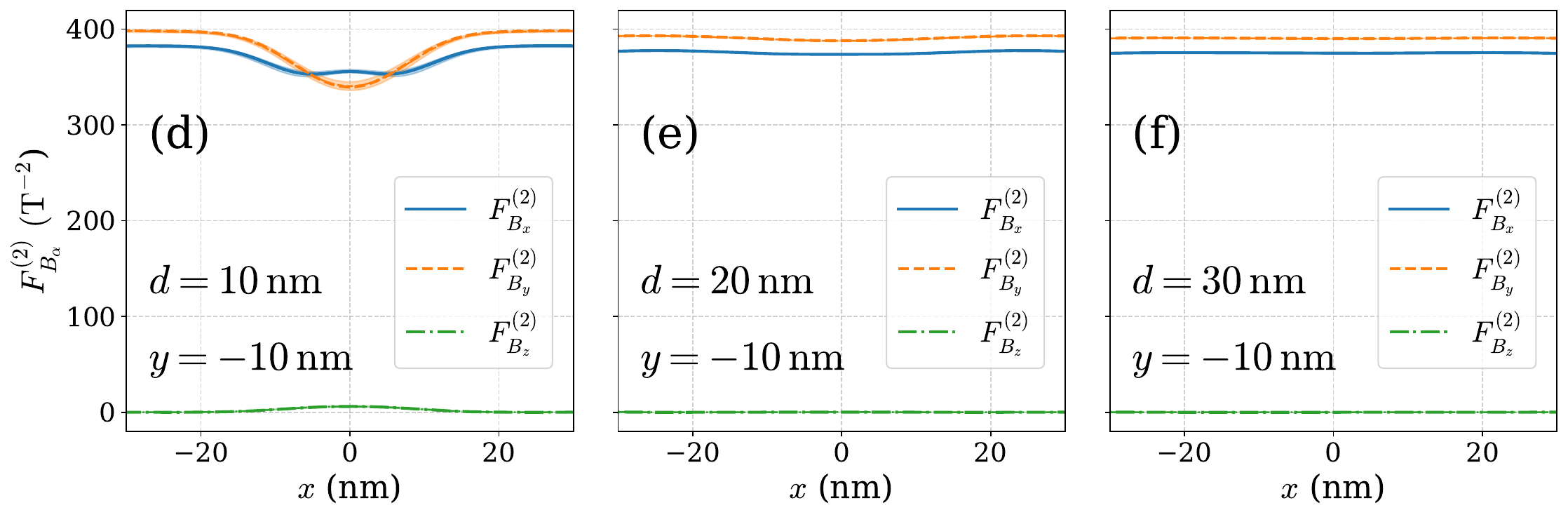}
\includegraphics[width=16cm]{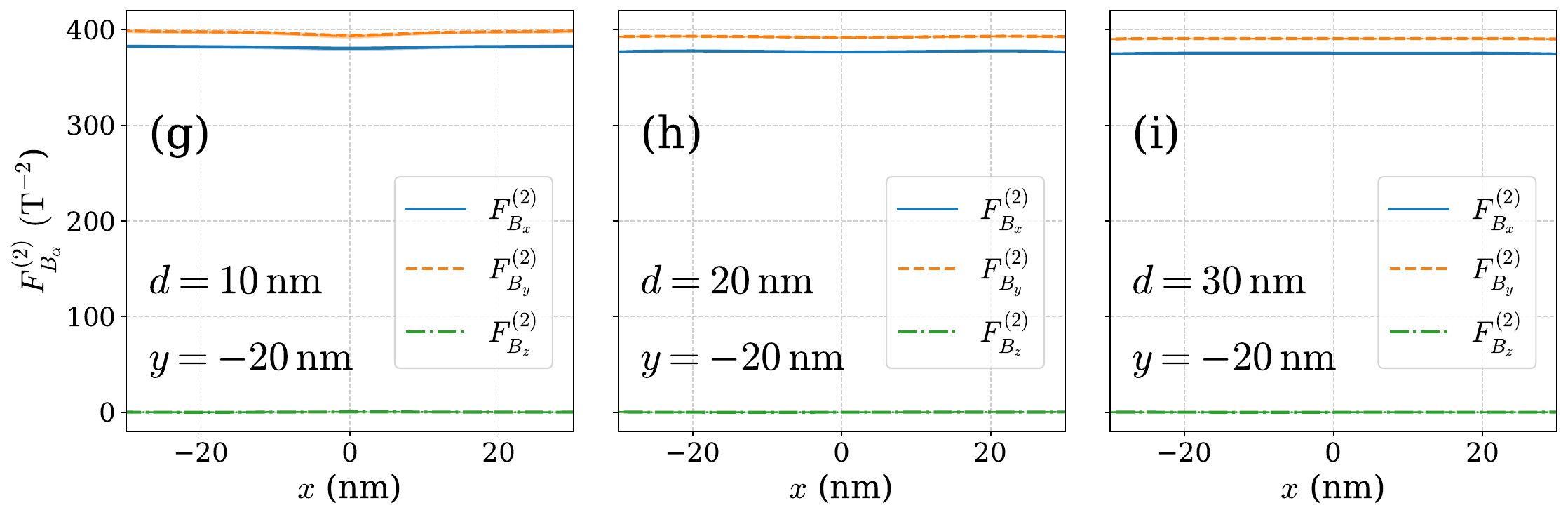}
\caption{The QFI $x$-profiles of $F^{(2)}_{B_\alpha}$ for measurements of the skyrmion's stray magnetic field components $B_\alpha(x,y)$ at $y$ = 0, -10, and -20~nm. Solid lines correspond to $T$ = 0~K; thin lines and shaded areas represent the mean and standard deviation across realizations at 100~K. The system is prepared in the ground state $\ket{\psi_2}$.}\label{fig:5}
\end{figure*}

\section{Results}
\label{sec:results}

We proceed with the comparison of analytical and numerical results. Details of the micromagnetic simulations are provided in Appendix~\ref{app:SimulationDetails}. Fig.~\ref{fig:1} establishes the magnetic configuration underlying the sensing problem through the $z$-averaged spatial magnetization maps $\mathbf{m}(x, y)$ of a central N\'eel skyrmion. At $T = 0\,\mathrm{K}$ (Fig.~\ref{fig:1}(a)), the out-of-plane magnetization reverses within a localized core ($m_z = -1$, black) surrounded by a continuous azimuthal color ring ($+x$ red, $+y$ green, $-x$ cyan, $-y$ magenta) that confirms a symmetric radial N\'eel texture. In a single stochastic realization at $T = 100~\mathrm{K}$ (Fig.~\ref{fig:1}(b)), thermal fluctuations introduce noticeable spatial noise across the background and domain wall, yet the reversed core and radial N\'eel-like ring remain clearly identifiable. Averaging over 100 independent realizations at $T = 100\,\mathrm{K}$ (Fig.~\ref{fig:1}(c)) smooths out these fluctuations, recovering a symmetric profile closely resembling the $T = 0\,\mathrm{K}$ state. Thus, the finite-temperature system retains a well-defined, localized magnetic object whose stray field can be interrogated by the NV center. While these maps confirm structural persistence across the 100 realizations, determining the skyrmion's exact lifetime or thermodynamic stability would require additional temporal or free-energy analysis.

Fig.~\ref{fig:2} shows how this texture is represented in the stray field at $T=0\,\mathrm{K}$ and averaged over realizations at $T=100\,\mathrm{K}$. The continuous lines represent the actual values of the stray field at  $T=100\,\mathrm{K}$ corresponding to the magnetic textures plotted in  Fig.\ref{fig:1}(a). On the central cut, $y=0$, the in-plane component $B_x$ is approximately antisymmetric about $x=0$, whereas $B_z$ is approximately symmetric and $B_y$ vanishes by the reflection symmetry of the centered configuration. At $d=10\,\mathrm{nm}$, $B_z$ has a pronounced negative central minimum, approximately $-13\,[\mathrm{mT}]$, against a positive surrounding field. The local structure in $B_x$ on either side of the center provides an additional signature of the magnetic core. Moving to $y=-10\,\mathrm{nm}$ reduces the central depression in $B_z$ and produces a substantial $B_y$ contribution. At $y=-20\,\mathrm{nm}$, the central features are much weaker. The lateral position therefore determines which field component most clearly resolves the localized texture. Increasing the distance $d$ between NV-center and skyrmion texture, strongly reduces the narrow central features. In particular, the sign reversal of $B_z$ on the central cut at $d=10\,\mathrm{nm}$ is absent from the corresponding profiles at $20$ and $30\,\mathrm{nm}$. This behavior is consistent with magnetostatic spatial filtering: field variations with large in-plane wave number are attenuated more rapidly with height than broad variations \cite{Dovzhenko2018}. Using thin lines and shaded areas, we represent the mean and standard deviation of the stray magnetic field at finite temperature $T=100$ K, including thermal fluctuations of the magnetic texture. As shown, the standard deviation is spatially non-uniform and depends on both $x$ and $y$. As the vertical sensor height $d$ increases, the standard deviation decreases. The maximal values of the standard deviation, $\Delta B\approx 3$ mT, observed for $d=10$ nm at a particular $(x,y)$, impose a limit on the accuracy of measuring weak fields.

Fig. \ref{fig:3} compares the transverse-field QFI $F_{B_x}^{(k)}$ of the two upper spin eigenstates, $k=0,1$, and the ground state, $k=2$, along the cuts $y=0,-10$, and $-20\,\mathrm{nm}$. At each position, the derivative is taken with respect to $B_x$ at fixed $B_y$ and $B_z$, while the eigenstates themselves are evaluated at the full local field. Thus, these profiles describe sensitivity to a field component rather than to the scan coordinate. The solid curves refer to the relaxed $T=0\,\mathrm{K}$ configuration. At $T=100\,\mathrm{K}$, the thin curves and shaded bands show the mean and standard deviation of the QFI evaluated separately for the $100$ stochastic magnetic configurations described in Appendix~\ref{app:SimulationDetails}. The temperature dependence therefore enters through the fluctuating stray field; it does not represent a thermal mixed state of the NV spin.

The upper-state profiles in Fig. \ref{fig:3}(a)--3(f) exhibit pronounced spatial selectivity. For $d=10\,\mathrm{nm}$ on the central cut $y=0$, narrow regions of enhancement occur on either side of the core, near $x\simeq\pm10\,\mathrm{nm}$, with values of order $10^{3}\,\mathrm{T}^{-2}$. On the displaced cut $y=-10\,\mathrm{nm}$, the enhancement moves closer to the center and reaches order
$10^{4}\,\mathrm{T}^{-2}$ in the zero-temperature profiles. By $y=-20\,\mathrm{nm}$, the pronounced features have largely disappeared and the response is close to a background of a few $10^{2}\,\mathrm{T}^{-2}$. Increasing the height generally suppresses the sharp transverse-QFI enhancements, although the dependence is not a uniform rescaling. In particular, $F_{B_x}^{(1)}$ at $d=20\,\mathrm{nm}$ develops a strong central suppression on the $y=0$ cut, whereas $F_{B_x}^{(0)}$ retains a broad enhancement. The narrow minima in Fig.~\ref{fig:3}(d) further distinguish the two upper states. According to Eq.~(\ref{QFI NV 5}), such differences involve both the energy gaps and the spin matrix elements connecting each state to the other two levels. The size of an energy gap alone therefore does not determine the transverse response.

Thermal averaging preserves the main spatial organization but modifies the sharp structures. The largest dispersion occurs around the strong central features at $d=10\,\mathrm{nm}$ and $y=-10\,\mathrm{nm}$ [Figs.~\ref{fig:3}(b) and ~\ref{fig:2}(d)], where the standard-deviation bands become comparable to the mean. The mean profiles smooth some of the zero-temperature structure and partially fill the central depressions. 

The ground-state profiles in Figs.~\ref{fig:3}(g)--(i) vary over a much narrower range, approximately $(3.2$--$4.5)\times10^{2}\,\mathrm{T}^{-2}$. For $d=10\,\mathrm{nm}$ and $y=0$, a central maximum of about $4.4\times10^{2}\,\mathrm{T}^{-2}$ is accompanied by two neighboring
minima near $3.3\times10^{2}\,\mathrm{T}^{-2}$. On the $y=-10\,\mathrm{nm}$ cut, this pattern becomes a broad depression, while at $y=-20\,\mathrm{nm}$ it is almost absent. For heights of $20$ and $30\,\mathrm{nm}$, the curves remain close to $3.7$--$3.8\times10^{2}\,\mathrm{T}^{-2}$ with weak spatial modulation. The thermal mean closely follows the zero-temperature ground-state response, and its relative dispersion is much smaller than near the upper-state enhancements. Thus, the upper states offer large transverse QFI in selected regions, whereas the ground state provides a more uniform response and can exceed the upper-state QFI away from those regions.

Figure~\ref{fig:4} reveals a stronger dependence of the longitudinal QFI $F_{B_z}^{(k)}$ on both the selected eigenstate and the sensor position. The two upper-state profiles are nearly coincident, but their height dependence is distinctly nonmonotonic. On the central cut $y=0$, the $d=10\,\mathrm{nm}$ curves contain narrow enhancements of order $10^{5}\,\mathrm{T}^{-2}$ on either side of a deep central minimum. At $d=20\,\mathrm{nm}$, the central region instead develops a broad, weakly split maximum approaching $10^{6}\,\mathrm{T}^{-2}$. Increasing the height further to
$30\,\mathrm{nm}$ reduces this feature to a broad response of order $10^{4}\,\mathrm{T}^{-2}$. On the $y=-10\,\mathrm{nm}$ cut, the strongest zero-temperature enhancements occur at $d=10\,\mathrm{nm}$ and reach order $10^{6}\,\mathrm{T}^{-2}$, with a narrow minimum between them. At $y=-20\,\mathrm{nm}$, the upper-state profiles are much smoother; over the displayed interval their QFI increases with height, with the $30\,\mathrm{nm}$ curves lying above those at $20$ and $10\,\mathrm{nm}$. Consequently, neither the smallest height nor the largest local stray-field magnitude universally maximizes the longitudinal eigenstate QFI.

The near equality of $F_{B_z}^{(0)}$ and $F_{B_z}^{(1)}$ is consistent with a dominant contribution from transitions between the two upper spin eigenstates. Their shared contribution is
\begin{eqnarray}
 W_{01}^{(z)} =4\gamma^2\frac{\left|\langle\psi_1|S_z|\psi_0\rangle\right|^2}{(E_0-E_1)^2}.
 \label{eq:upper_pair_longitudinal_contribution}
\end{eqnarray}
It enters the QFI of either state with the same value. When this term dominates the contributions involving $|\psi_2\rangle$, the two profiles become almost identical. Changing the sensor height changes all components of the local field and hence both the upper-level separation and the transition matrix element. A weaker stray field can therefore produce a larger QFI if the resulting eigenstate response is stronger. The spatial peaks are consistent with this matrix-element and gap dependence; identifying a particular peak with a specific avoided crossing would require the corresponding local spectrum.

The finite-temperature statistics are especially informative near the sharp upper-state features. At $d=10\,\mathrm{nm}$ and $y=-10\,\mathrm{nm}$ [Figs.~\ref{fig:4}(b) and \ref{fig:4}(e)], the thermal mean fills much of the deep zero-temperature central minimum and forms a broad region of enhanced QFI, accompanied by a large standard deviation. By comparison, the broad $d=20\,\mathrm{nm}$ enhancement on the $y=0$ cut retains its overall shape with a smaller relative spread. Thermal fluctuations therefore do not simply reduce every QFI value: they redistribute the response in position and can lift a local minimum through the nonlinear dependence of the eigenstates on the field. The mean of the realization-resolved QFI is generally different from the QFI evaluated at the mean stray field.

The ground-state longitudinal response in Figs.~\ref{fig:4}(g)--\ref{fig:4}(i) remains far smaller. At $d=10\,\mathrm{nm}$, its largest values are of order $1$--$10\,\mathrm{T}^{-2}$, rather than uniformly below $1\,\mathrm{T}^{-2}$. For $d=20\,\mathrm{nm}$, the broad maxima are typically of order $10^{-1}\,\mathrm{T}^{-2}$, while $d=30\,\mathrm{nm}$ gives central values of order $10^{-3}$--$10^{-2}\,\mathrm{T}^{-2}$. Deep, spatially localized minima extend down to the lower range of the logarithmic plots. At $y=0$, the central minimum is consistent with the axial symmetry point, where the transverse field vanishes and the ground eigenvector has no longitudinal field response. The general eigenstate-QFI expression at zero magnetic field is derived in Appendix~\ref{app:zero-field-limit}, while the explicit calculation for the NV ground state is presented in Appendix~\ref{app:explicit-ground-state}. Away from such points, transverse mixing generates a finite but still weak $F_{B_z}^{(2)}$. Thermal fluctuations modify and can lift the narrow minima, while preserving the broad separation between the longitudinal responses of the ground and upper states.

The thin curves quantify the average of the individual-eigenstate benchmarks over the simulated magnetic ensemble, and the shaded bands quantify their dispersion. They are not confidence intervals
for an experimentally estimated field. If the magnetic realization is unresolved during a measurement, the relevant state or outcome distribution must be averaged before calculating its accessible information. The plotted mean QFI should therefore not be identified directly with the QFI of a fluctuation-averaged NV state or with a measured sensitivity.

Figure~\ref{fig:5} compares the three field-component QFIs of the ground state $|\psi_2\rangle$ on a common linear scale. Across the displayed cuts and heights, $F_{B_x}^{(2)}$ and $F_{B_y}^{(2)}$ remain of order $4\times10^{2}\,\mathrm{T}^{-2}$, whereas $F_{B_z}^{(2)}$ is much smaller. The longitudinal curve is consequently close to the horizontal axis on this scale; its nonzero values and deep minima are resolved in the logarithmic plots of Figs.~\ref{fig:5}(g)--(i). Thus, the visual proximity of the green curve to zero should not be interpreted as an identically vanishing longitudinal QFI.

The most pronounced transverse modulation occurs at $d=10\,\mathrm{nm}$. On the central cut $y=0$, both transverse components have a maximum at the core, with neighboring depressions that are deeper for $F_{B_x}^{(2)}$. On the $y=-10\,\mathrm{nm}$ cut, the central structure becomes a depression
and the transverse curves cross: near $x=0$, $F_{B_x}^{(2)}>F_{B_y}^{(2)}$, whereas farther from the core the ordering is reversed. Therefore, the statement that $F_{B_y}^{(2)}$ is larger everywhere is not supported by the revised profiles. At $y=-20\,\mathrm{nm}$, and particularly at heights of $20$ and $30\,\mathrm{nm}$, the transverse response is nearly uniform, with $F_{B_y}^{(2)}$ generally slightly above $F_{B_x}^{(2)}$. The thermal means remain close to the zero-temperature transverse curves and their standard-deviation bands are narrow on the displayed scale, indicating a small relative variation of this ground-state response within the simulated ensemble.

These observations separate two properties of the sensor. The ground state retains a substantial transverse eigenstate response over a broad spatial region, but its contrast between different scan
positions decreases as the height increases. A finite background QFI is therefore compatible with weak spatial contrast of the skyrmion signature. The modest transverse anisotropy and the much stronger suppression of the longitudinal component can be understood from the zero-field and axial-field limits of the same Hamiltonian, while the local reversal of the transverse ordering reflects finite-field mixing.

We note that a zero magnetic field does not imply a zero derivative with respect to that field. The quantum Fisher information (QFI) at $\bm B=\bm 0$ describes how distinguishable the zero-field state is from states produced by infinitesimally small fields. It depends on the nearby parameter-dependent state family, not only on the state at the
evaluation point~\cite{Paris2009}. At zero field, for $D>|E|$, the lowest state is $\ket{m_s=0}$. The transverse operators couple this state to superpositions of $\ket{m_s=+1}$ and $\ket{m_s=-1}$ with excitation energies $D+E$ and $D-E$, respectively. Direct substitution into
Eq.~\ref{QFI NV 5} gives
\begin{eqnarray}\label{eq:ground_limit}
&&\left.F_{B_x}^{(2)}\right|_{\mathbf B=0}=\frac{4\gamma^2}{(D+E)^2},\nonumber\\
&&\left.F_{B_y}^{(2)}\right|_{\mathbf B=0}=\frac{4\gamma^2}{(D-E)^2},\\
&&\left.F_{B_z}^{(2)}\right|_{\mathbf B=0}=0.\nonumber
\end{eqnarray}
Here $E$ denotes the energy coefficient multiplying $S_x^2-S_y^2$ in Eq.~(\ref{Hamiltonian 1}), and $\gamma=g_e\mu_B$ in the same energy convention. The vanishing longitudinal result follows from $S_z\ket{m_s=0}=0$. For weak fields these relations explain the leading transverse scale and the suppression of the longitudinal response. They also show how a positive transverse splitting can yield $F_{B_y}^{(2)}>F_{B_x}^{(2)}$. 

If only transversal field components are zero $B_x=B_y=0$, then 
\begin{eqnarray}\label{eq: zeroBxBy limit}
&&\left.F_{B_x}^{(2)}\right|_{B_x=B_y=0}=4\gamma^2\frac{(D-E)^2+b_z^2}{(D^2-E^2-b_z^2)^2},\nonumber\\
&&\left.F_{B_y}^{(2)}\right|_{B_x=B_y=0}=4\gamma^2\frac{(D+E)^2+b_z^2}{(D^2-E^2-b_z^2)^2},\\
&&\left.F_{B_z}^{(2)}\right|_{B_x=B_y=0}=0.\nonumber
\end{eqnarray} If $b_z=\gamma B_z=0$, we recover Eq.\ref{eq:ground_limit}.

At finite local fields, state mixing modifies these limiting values and generates the small nonzero longitudinal QFI in the figures. The ground-state suppression concerns the information encoded in the eigenvector itself. It does not imply that longitudinal fields cannot be detected through NV transition frequencies or through a coherently evolving superposition. Those protocols encode information in different families of probe states and require their own precision analysis. Together, the figures identify complementary operating regimes. Ground-state preparation gives a relatively uniform transverse response over the scanned region. The upper spin eigenstates provide much larger longitudinal QFI at selected positions, with a stronger dependence on the local field configuration. A small sensor height resolves the
localized magnetic structure more clearly, but maximizing the QFI at one point is a different objective from maximizing the distinguishability of different skyrmion profiles over an entire scan.

For a locally unbiased estimate based on independent preparations of the specified eigenstate, Eq.~(\ref{quantum Fisher information}) gives the single-parameter benchmark
\begin{eqnarray}
\delta B_{\alpha,\mathrm{QCR}}^{(k)}=\frac{1}{\sqrt{N F_{B_\alpha}^{(k)}}},\qquad \Delta B_\alpha\geq\delta B_{\alpha,\mathrm{QCR}}^{(k)}.
 \label{eq:precision_benchmark}
\end{eqnarray}
For example, a representative ground-state transverse value $F\simeq4\times10^2\,[\mathrm{T}^{-2}]$ corresponds to $\delta B_{\mathrm{QCR}}\simeq50\,[\mathrm{mT}]/\sqrt N$, whereas $F\simeq10^5\,[\mathrm{T}^{-2}]$ corresponds to $3.2\,\mathrm{mT}/\sqrt N$. These are bounds for the specified state families and repetition count, not measured noise floors. Attainability requires an appropriate measurement and estimator. Expressing a sensitivity per square root of bandwidth would additionally require the preparation and interrogation times, readout statistics, and sensor dynamics.

For estimating a texture parameter $q$, such as the skyrmion position or radius, its effect on the field must also be included. If $q$ enters the NV Hamiltonian only through $\mathbf B(q)$, the QFI transforms as
\begin{eqnarray}\label{eq:texture_parameter}
F_q^{(k)}=\sum_{\alpha,\beta=x,y,z}\frac{\partial B_\alpha}{\partial q}\mathcal F_{\alpha\beta}^{(k)}\frac{\partial B_\beta}{\partial q},
\end{eqnarray}
where $\mathcal F^{(k)}$ is the field QFI matrix, whose diagonal entries are $F_{B_\alpha}^{(k)}$, \cite{Liu2020}. Thus, large diagonal field QFI alone does not establish an optimal position or radius resolution: the field gradients with respect to the texture parameter and the off-diagonal matrix elements also matter. The present profiles provide the component-resolved eigenstate response needed to guide that more complete analysis.

\section{Analytical test for the tilted NV orientation}

For the rotation convention in the manuscript (see Appendix~\ref{app:geometry}), we write
\begin{eqnarray}
R_0(\theta,\phi)=
\begin{pmatrix}
\cos\theta\cos\phi&\cos\theta\sin\phi&-\sin\theta\\
-\sin\phi&\cos\phi&0\\
\sin\theta\cos\phi&\sin\theta\sin\phi&\cos\theta
\end{pmatrix}.
\end{eqnarray}
The NV axis fixes $\theta$ and $\phi$, but a nonzero $E$ additionally requires the orientation of its transverse principal axes. Introduce
their rotation $\chi$ about the NV axis explicitly:
\begin{eqnarray}
R=Q(\chi)R_0,\qquad
Q(\chi)=\begin{pmatrix}
\cos\chi&\sin\chi&0\\-\sin\chi&\cos\chi&0\\0&0&1
\end{pmatrix}.
\label{nvsol:roll}
\end{eqnarray}
The choice made in the manuscript is $\chi=0$; it is a specified strain-axis orientation, not a consequence of the NV-axis tilt alone. At zero total field and $D>|E|$, the nondegenerate ground state is
$\ket{0}$, with NV-frame QFI matrix
\begin{eqnarray}
\mathsf F_{\rm NV}^{(g)}(\bm0)=
\operatorname{diag}\left(
\frac{4\gamma^2}{(D+E)^2},
\frac{4\gamma^2}{(D-E)^2},0\right).
\label{nvsol:groundQFI}
\end{eqnarray}
These transverse entries are obtained by differentiating the full Hamiltonian before evaluating at zero field. They are nonzero even though the eigenstate at that point is $\ket{0}$. Since $\mathsf F_{\rm lab}=R^{\mathsf T}\mathsf F_{\rm NV}R$, the QFI for the laboratory film-normal component is
\begin{eqnarray}
F_{B_z^{\rm lab}}^{(g)}(\bm0)=
4\gamma^2\sin^2\theta
\left[\frac{\cos^2\chi}{(D+E)^2}
     +\frac{\sin^2\chi}{(D-E)^2}\right].
\label{nvsol:tiltedzero}
\end{eqnarray}
For $|E|\ll D$ and $\theta=\arccos(1/\sqrt3)$,
\begin{eqnarray}
F_{B_z^{\rm lab}}^{(g)}(\bm0)\simeq
\frac23\frac{4\gamma^2}{D^2}
\simeq2.54\times10^2\,\mathrm{T^{-2}},
\end{eqnarray}
using $D/h=2.87\,\mathrm{GHz}$ and $\gamma/h=28\,\mathrm{GHz\,T^{-1}}$.

Finally we propose the experimentally feasible general recipe that includes not only stray field but external bias field. For a representative (100) surface, we choose laboratory axes as follows: $x\parallel[010]$, $y\parallel[001]$, $z\parallel[100]$ and an NV along $[111]$. Then $\theta=\arccos(1/\sqrt3)$ and $\phi=\pi/4$. For the explicit transverse-axis choice $\chi=0$ we deduce:
\begin{eqnarray}
R=\begin{pmatrix}
1/\sqrt6&1/\sqrt6&-\sqrt{2/3}\\
-1/\sqrt2&1/\sqrt2&0\\
1/\sqrt3&1/\sqrt3&1/\sqrt3
\end{pmatrix}.
\label{nvsol:R100}
\end{eqnarray}
At every scan position the correct procedure is to form the total magnetic field
\begin{eqnarray}
\bm B^{\rm NV}(x,y,d)=
R[\bm B_{\rm stray}^{\rm lab}(x,y,d)+\bm B_{\rm bias}^{\rm lab}],
\end{eqnarray}
diagonalize Eq.~\ref{Hamiltonian 1} at this rotated field, and evaluate
\begin{eqnarray}
&&\mathsf F_{\alpha\beta}^{(k),\rm lab}=4\gamma^2\operatorname{Re}\sum_{m\ne k}\frac{\langle\psi_k|G_\alpha|\psi_m\rangle\langle\psi_m|G_\beta|\psi_k\rangle}{(\mathcal E_k-\mathcal E_m)^2},\nonumber\\
&&G_\alpha=\sum_{i=x',y',z'}R_{i\alpha}S_i.
\label{nvsol:labQFI}
\end{eqnarray}

The tilted-axis analysis connects the idealized geometry used in the main calculations with a conventional experimental configuration. For a (100)-oriented diamond with an NV axis along [111], the polar angle is ($\theta\simeq54.7^\circ$), and the field QFI must be transformed from the NV frame to the laboratory frame. The analytical zero-field results illustrate the effect of sensor orientation but do not replace a full spatial calculation for the tilted geometry. Such a calculation, accounting for the nonuniform three-component skyrmion stray field, would require evaluating the Hamiltonian and QFI matrix at each sensor position to assess the robustness of the reported spatial QFI enhancements.

\section{Conclusions}
\label{sec:conclusions}

We have combined micromagnetic stray-field calculations with the QFI of the spin-one NV Hamiltonian to examine how the stray field of a localized Néel skyrmion affects the information about the local magnetic field encoded in the sensor eigenstates. The calculations reveal a pronounced dependence on the estimated field component and the chosen spin state. The ground state has a comparatively uniform transverse QFI of order $10^2\,\mathrm{T}^{-2}$ and a much weaker longitudinal response. The two upper spin eigenstates instead exhibit large, spatially localized longitudinal enhancements, reaching approximately $10^5\,\mathrm{T}^{-2}$ or higher in the displayed profiles. This contrast follows from the different spin matrix elements and energy gaps that govern each eigenstate’s response to a field variation. The sensor height controls the spatial detail present in the measured field. Increasing the separation from 10 to 30 nm smooths the central skyrmion signatures and reduces their contrast relative to the broad field background. However, the local QFI for a field component can increase in some regions as the height changes. The optimal geometry must therefore be chosen according to the estimation task, rather than from field amplitude or local QFI alone. The magnetic configuration at 100 K modifies the detailed spatial profiles while retaining the main distinction between transverse ground-state response and longitudinal upper-state response. From a metrological perspective, these results identify the NV spin states and sensor positions that can provide the most information about a selected component of the local skyrmion stray field. For the estimation of an individual field component $B_i$, the QFI determines the quantum Cramér--Rao bound on its uncertainty:
\begin{eqnarray}
\Delta B_i \geq \frac{1}{\sqrt{N F_{B_i}}}, 
\end{eqnarray}
where $F_{B_i}$ is the QFI with respect to that component and $N$ is the number of independent measurement repetitions. Thus, the calculated QFI maps provide a spatially resolved benchmark for the potential precision of NV-based magnetic-field sensing. However, this bound refers to ideal measurements on the considered field-dependent eigenstates and should not be identified directly with the sensitivity achievable in an experimental NV magnetometer.  Extending this benchmark to an experimental sensing protocol requires the state-preparation procedure, time-dependent encoding, readout, and magnetic fluctuations to be included. Extending it to skyrmion parameter reconstruction additionally requires evaluating the QFI matrix with respect to the skyrmion parameters and accounting for the dependence of the field on those parameters. These extensions would connect the component-dependent response identified here to quantitative estimates of skyrmion position, size, and profile.

\section*{Acknowledgments}
\label{sec:ack}
M.I.B. and A.V.C. acknowledge support from the BMFTR project 01DK24006 PLASMA-SPIN-ENERGY. A.V.H. acknowledges support from a grant by the National Academy of Sciences (NAS) of Ukraine to research laboratories/groups of young scientists of the NAS of Ukraine for conducting research in priority areas of science and technology (Grant No. 26/01-2026(7), RC 0126U002200). O.A.T. acknowledges the support from the Australian Research Council (Grant No. DP200101027) and the NCMAS grant. A.S. acknowledges support from Grant No. JSF-22-10-0001A of Julian Schwinger Foundation for Physics Research.

\section*{Data availability}
The data that support the findings of this article are openly available ~\cite{Bratchenko2026}.

\appendix

\section{Stray magnetic field}
\label{app:stray-field}

The micromagnetic software package \texttt{mumax+} produces the fields directly. In our numeric calculations we used stray fields extracted from \texttt{mumax+}. On the other hand, the following analytic approximation illustrates the meaning of the stray magnetic field in the measurement procedure. The stray magnetic field of the skyrmion texture in the units of $B_0=\frac{\mu_0M_s}{2}$,  $B\equiv B/B_0$ has the following form:
\begin{eqnarray}\label{stray field explicit}
&& \mathcal B_x=\alpha_z\bm\ast\partial_x\bigl(\nabla_\parallel\!\cdot\mathbf m_\parallel\bigr)
-\alpha_\parallel\bm\ast\partial_x m_z,\nonumber\\
&&\mathcal B_y=\alpha_z\bm\ast\partial_y\bigl(\nabla_\parallel\!\cdot\mathbf m_\parallel\bigr)
-\alpha_\parallel\bm\ast\partial_y m_z,\\
&& \frac{2\mathcal B_z}{\mu_0M_s}=-\alpha_z\bm\ast\nabla_\parallel^2m_z-\alpha_\parallel\bm\ast(\nabla_\parallel\!\cdot\mathbf m_\parallel),\nonumber
\end{eqnarray}
where $\alpha_\parallel=\alpha_{x,y}$ and $\bm\ast$ denotes an in-plane convolution, $\bm m(x,y)$ is the magnetic texture of the skyrmion described by the unit vector $|\bm m|=1$, and the explicit form of the coefficients reads:
\begin{eqnarray}\label{coefficient}
&&\alpha_z(d,l)=\frac{l}{2\pi\sqrt{d^2+r^2}},\\
&&\alpha_{x,y}(d,l)=\frac{d\,l}{2\pi(d^2+r^2)^{3/2}}.\nonumber
\end{eqnarray}
Here $l$ is the thickness of the magnetic film, $d$ is vertical sensor height, while $r=|\boldsymbol\rho-\boldsymbol\rho'|$ is the lateral source-observation separation. We note that 
Eqs.(\ref{stray field explicit})-(\ref{coefficient}) correspond to a thin-film approximation
\cite{Dovzhenko2018}.

\section{The idealized aligned geometry and the conventional (100)-oriented geometry}
\label{app:geometry}

The magnetic film lies in the $xy$ plane, with its surface normal
along the laboratory $z$ axis. The NV center is located at
$\mathbf r_{\mathrm{NV}}=(x,y,d)$, where $d$ is the distance
between the NV center and the film surface. The total magnetic
field at the NV position, expressed in the laboratory frame, is
\begin{equation}
\mathbf B_{\mathrm{tot}}^{\mathrm{lab}}
=
\mathbf B_{\mathrm{stray}}^{\mathrm{lab}}
+
\mathbf B_{\mathrm{bias}}^{\mathrm{lab}},
\end{equation}
where $\mathbf B_{\mathrm{stray}}^{\mathrm{lab}}$ is the stray
field generated by the magnetic texture and
$\mathbf B_{\mathrm{bias}}^{\mathrm{lab}}$ is the external bias
field.

The intrinsic NV axis is the unit vector
\begin{eqnarray}
\label{eq:nv_axis}
&&\mathbf n_{\mathrm{NV}}=
(\sin\theta\cos\phi,\sin\theta\sin\phi,\cos\theta),\\
&&B_{\mathrm{NV}}=
\mathbf n_{\mathrm{NV}}\cdot
\mathbf B_{\mathrm{tot}}^{\mathrm{lab}}.
\nonumber
\end{eqnarray}
Here, $\theta$ and $\phi$ are the polar and azimuthal angles,
respectively, defining the orientation of the NV axis with
respect to the laboratory frame. Thus, in the predominantly
axial magnetometric regime, the measured field is
\begin{eqnarray}
\label{eq:nv_projection}
&&B_{\mathrm{NV}}(x,y,d)=
B_{x,\mathrm{tot}}^{\mathrm{lab}}\sin\theta\cos\phi
+B_{y,\mathrm{tot}}^{\mathrm{lab}}\sin\theta\sin\phi
\nonumber\\
&&+B_{z,\mathrm{tot}}^{\mathrm{lab}}\cos\theta.
\end{eqnarray}
For a (100) diamond surface parallel to the film, an appropriate NV orientation has $\theta=\arccos(1/\sqrt{3})\simeq54.7^\circ$. For more details and different angles we refer to the work~\cite{Dovzhenko2018}. Spin operators are defined in the NV frame $(x',y',z')$, with $z'$ along $\mathbf n_{\mathrm{NV}}$. If $R$ maps laboratory components into this frame, then $\mathbf B(x,y,d)=R\mathbf B_{\mathrm{tot}}^{\mathrm{lab}}$. For definiteness, a right-handed reference choice is
\begin{eqnarray}\label{eq:nv_rotation}
R=\begin{pmatrix}
 \cos\theta\cos\phi&\cos\theta\sin\phi&-\sin\theta\\
 -\sin\phi&\cos\phi&0\\
 \sin\theta\cos\phi&\sin\theta\sin\phi&\cos\theta
 \end{pmatrix}. 
\end{eqnarray}
In the idealized aligned geometry $\phi=0$,  $\theta=0$, corresponding to $R=\mathcal{I}_3$. Therefore, the NV axis is parallel to the sample's normal. This configuration serves as a reference geometry and can be experimentally realized using a (111)-oriented diamond with an appropriately selected NV orientation perpendicular to the surface. The more conventional (100)-oriented geometry is discussed separately in Sec. V.

\section{The eigenvalues and eigenstates}
\label{app:eigenvalues-eigenstates}

We consider the spin--1 NV-center Hamiltonian
\begin{eqnarray}
&&\hat H_{\mathrm{NV}}=D\left[\hat S_{z}^{\,2}-\frac{S(S+1)}{3}\hat I\right]+E\left(\hat S_{x}^{\,2}-\hat S_{y}^{\,2}\right)\nonumber\\
&&+g_e\mu_B\sum_{i=x,y,z}B_i\hat S_i,
\end{eqnarray}
with $S=1$. We define
\begin{eqnarray}
\gamma=g_e\mu_B,\qquad b_\alpha=\gamma B_\alpha, \qquad \Delta = E,
\end{eqnarray}
and work in the basis
\begin{eqnarray}
\{|+1\rangle,\ |0\rangle,\ |-1\rangle\}.
\end{eqnarray}
The spin--1 matrices are
\begin{eqnarray}
&&S_x=\frac{1}{\sqrt2}
\begin{pmatrix}
0&1&0\\
1&0&1\\
0&1&0
\end{pmatrix},\nonumber\\
&& S_y=\frac{1}{\sqrt2}
\begin{pmatrix}
0&-i&0\\
i&0&-i\\
0&i&0
\end{pmatrix},
\\
&&S_z=\begin{pmatrix}
1&0&0\\
0&0&0\\
0&0&-1
\end{pmatrix}.\nonumber
\end{eqnarray}
Since  $S(S+1)=2$, the Hamiltonian becomes
\begin{eqnarray}
H_{\rm NV}=
\begin{pmatrix}
\dfrac{D}{3}+b_z & \dfrac{b_x-i b_y}{\sqrt2} & E\\[6pt]
\dfrac{b_x+i b_y}{\sqrt2} & -\dfrac{2D}{3} & \dfrac{b_x-i b_y}{\sqrt2}\\[6pt]
E & \dfrac{b_x+i b_y}{\sqrt2} & \dfrac{D}{3}-b_z
\end{pmatrix}.
\end{eqnarray}
The eigenvalues and states of the Hamiltonian Eq.(\ref{Hamiltonian 1}) read
\begin{eqnarray}\label{eigenvalues and states}
&& \mathcal E_k=\lambda_k-2D/3,\nonumber\\
&& |\psi_k\rangle =\frac{1}{\mathcal N_k}
\begin{pmatrix}
v_{k,+}\\
v_{k,0}\\
v_{k,-}
\end{pmatrix}.
\end{eqnarray}
Here, we introduced the following notations: 
\begin{eqnarray}\label{notations 1}
&&v_{k,+}=\frac{b_-^2}{2}+\Delta\lambda_k,\nonumber\\
&&v_{k,0}=\frac{\Delta b_+-(D+b_z-\lambda_k)b_-}{\sqrt2},\\
&&v_{k,-}=-\lambda_k(D+b_z-\lambda_k)-\frac{b_x^2+b_y^2}{2},\nonumber
\end{eqnarray}
\begin{eqnarray}\label{notations 2}
\mathcal N_k=\sqrt{|v_{k,+}|^2+|v_{k,0}|^2+|v_{k,-}|^2},
\end{eqnarray}

\begin{eqnarray}\label{notations 3}
&&\lambda_k=\frac{2D}{3}+\frac{2R}{3}\cos\left[\frac{1}{3}\arccos\left(-\frac{27q}{2R^3}\right)-\frac{2\pi k}{3}\right],\nonumber\\
&&q=\frac{2D^3}{27}-\frac{2D}{3}(\Delta^2+b_z^2)+\frac{D}{3}(b_x^2+b_y^2)-\\
&&\Delta(b_x^2-b_y^2),\nonumber
\end{eqnarray}
\begin{eqnarray}\label{notations 3}
&&R=\sqrt{D^2+3(\Delta^2+b^2)},\\
&&b^2=b_x^2+b_y^2+b_z^2,\nonumber
\end{eqnarray}
with  $\gamma=g_e\mu_B$, $b_\pm=b_x\pm ib_y$, $b_\alpha=\gamma B_\alpha$, $\alpha=x,y,z$, $\Delta=E$. 
If the transversal magnetic field components are zero $B_x=B_y=0$, then the eigenvalue and ground state are
\begin{eqnarray}\label{transversal field zero}
&& \mathcal E_g=\mathcal E_2=-2D/3,\nonumber\\
&& |\psi_g\rangle =|\psi_2\rangle =
\begin{pmatrix}
0\\
1\\
0
\end{pmatrix}.
\end{eqnarray} 
We note that the exceptional expression Eq.(\ref{transversal field zero}) 
is needed because Eq.~(\ref{notations 1})'s eigenvector formula gives a zero vector for the ground branch at $B_x=B_y=0$. Strictly, $|\psi_2\rangle$ remains the ground state in this axial case only while $D>\sqrt{E^2+(\gamma B_z)^2}$, which is reasonable assumption since the barrier $D$ is the large parameter of the theory.

\section{Micromagnetic simulation details}
\label{app:SimulationDetails}

Micromagnetic simulations were performed using the \texttt{mumax+}~\cite{Moreels2026} framework to model the magnetization texture of an isolated N\'eel skyrmion and its resulting stray magnetic field at temperatures of $T = 0\,\text{K}$ and $T = 100\,\text{K}$.

The simulated ferromagnetic film had dimensions of $100\,\text{nm} \times 100\,\text{nm} \times 1\,\text{nm}$ and was discretized into a finite-difference grid of $200 \times 200 \times 2 $ cells, corresponding to a cell size of $0.5\,\text{nm} \times 0.5\,\text{nm} \times 0.5\,\text{nm}$. Neumann boundary conditions were applied at the sample edges, and dipole--dipole interactions were included throughout all simulations. The material parameters used in the simulations~\cite{Sampaio2013,Zhang2016,Zhang_PRB_2016} included a ferromagnetic exchange stiffness of $A_{\text{ex}} = 1.5 \times 10^{-11}\,\text{J/m}$, an interfacial Dzyaloshinskii--Moriya interaction (DMI) strength of $D = 3.5 \times 10^{-3}\,\text{J/m}^2$, a uniaxial perpendicular magnetic anisotropy constant of $K_{u1} = 10^{6}\,\text{J/m}^3$ along the out-of-plane easy axis $\mathbf{u} = (0, 0, 1)$, a saturation magnetization of $M_{\text{sat}} = 0.58 \times 10^{6}\,\text{A/m}$, and a Gilbert damping parameter of $\alpha = 0.3$.

To initialize the magnetic state, an isolated N\'eel skyrmion with a downward-pointing core ($m_z = -1$) embedded in an upward-magnetized ferromagnetic background ($m_z = +1$) was nucleated at the center of the layer using the standard circular domain-wall ansatz~\cite{Rohart2013} and relaxed to its ground-state energy minimum at $T = 0\,\text{K}$. To obtain the finite-temperature configurations at $T = 100\,\text{K}$, the system was evolved from this relaxed state for $5\,\text{ps}$ under a stochastic thermal field across $N = 100$ independent realizations. This integration window of $5~\text{ps}$ is sufficient for the total energy of the system to thermalize to its equilibrium mean value at $100\,\text{K}$, while remaining short enough to neglect thermal Brownian diffusion of the skyrmion core.

For the ground state at $T = 0\,\text{K}$ and each of the $100$ stochastic realizations at $T = 100\,\text{K}$, the spatial profile of the stray magnetic field was computed using built-in \texttt{mumax+} routines at stand-off distances of $z = 10\,\text{nm}$, $20\,\text{nm}$, and $30\,\text{nm}$ above the film surface. Finally, the quantum Fisher information was evaluated individually for every realization, from which the ensemble mean and standard deviation were obtained.

\section{Free evolution and the QFI}
\label{app:free-evolution-qfi}

\subsection{E=0 case}  

Evolving the initial state for a specified time $t$ gives
\begin{eqnarray}
&&e^{-\ii H_{\rm ax}t/\hbar}\ket{\psi_{\rm in}}=\frac{e^{-\ii\mathcal E_0t/\hbar}\ket{0}+e^{-\ii\mathcal E_{+1}t/\hbar}\ket{+1}}{\sqrt2},\nonumber\\
&&\ket{\psi_{\rm R}(B_z,t)}=\frac{\ket{0}+e^{-\ii\phi(B_z,t)}\ket{+1}}{\sqrt2},\\
&&\phi(B_z,t)=\frac{(D+\gamma B_z)t}{\hbar},\nonumber
\label{nvsol:ramsey}
\end{eqnarray}
where the second line we omitted the common phase. At fixed $t$, we define for brevity the coefficient $a_t=\partial_{B_z}\phi=\gamma t/\hbar$.
Then we deduce:
\begin{eqnarray}\label{ramseyx:SQderivatives}
&&\ket{\partial_{B_z}\psi_{\rm R}}=-\frac{\ii a_t}{\sqrt2}e^{-\ii\phi}\ket{+1},\nonumber\\
&&\langle\partial_{B_z}\psi_{\rm R}|\partial_{B_z}\psi_{\rm R}\rangle
=\frac{a_t^2}{2},\\
&&\langle\psi_{\rm R}|\partial_{B_z}\psi_{\rm R}\rangle=-\frac{\ii a_t}{2}.\nonumber
\end{eqnarray}
Substitution into the pure-state yields QFI
\begin{eqnarray}\label{ramseyx:SQqfi}
&&F_{B_z}^{\rm R}=4\left[\langle\partial_{B_z}\psi_{\rm R}|\partial_{B_z}\psi_{\rm R}\rangle-|\langle\psi_{\rm R}|\partial_{B_z}\psi_{\rm R}\rangle|^2\right]\nonumber\\
&&=\left(\frac{\gamma t}{\hbar}\right)^2.
\end{eqnarray}
A phase-controlled second $\pi/2$ pulse followed by population readout is equivalent to projecting, before that pulse, onto the states
\begin{eqnarray}
&&\ket{m_0}=\frac{\ket{0}+e^{-\ii\varphi_{\rm mw}}\ket{+1}}{\sqrt2},\\
&&\ket{m_1}=\frac{\ket{0}-e^{-\ii\varphi_{\rm mw}}\ket{+1}}{\sqrt2}.\nonumber
\end{eqnarray}
Consequently, with $\Phi=\phi-\varphi_{\rm mw}$, one deduces
\begin{eqnarray}\label{ramseyx:SQprob}
&&p_0=|\langle m_0|\psi_{\rm R}\rangle|^2=\left|\frac{1+e^{-\ii\Phi}}{2}\right|^2=\nonumber\\
&&\frac{1+\cos\Phi}{2},\quad p_1=1-p_0.
\end{eqnarray}
For a binary measurement, differentiation of $p_1=1-p_0$ gives
\begin{eqnarray}\label{ramseyx:binary}
F_{\rm cl}=\frac{(\partial_{B_z}p_0)^2}{p_0}+\frac{(\partial_{B_z}p_1)^2}{p_1}=\frac{(\partial_{B_z}p_0)^2}{p_0(1-p_0)}.
\end{eqnarray}
Using $\partial_{B_z}p_0=-a_t\sin\Phi/2$ and $p_0(1-p_0)=\sin^2\Phi/4$ shows that $F_{\rm cl}^{\rm R}=a_t^2=F_{B_z}^{\rm R}$ at regular points $0<p_0<1$.

Let $L(t)$ be a real, locally field-independent coherence factor, $0\leq L(t)\leq1$. In the same two-state basis, a pure-dephasing model gives
\begin{eqnarray}\label{ramseyx:rhoSQ}
\rho_{\rm R}=\frac12
\begin{pmatrix}
1&L(t)e^{\ii\phi}\\
L(t)e^{-\ii\phi}&1
\end{pmatrix}.
\end{eqnarray}
Its Bloch vector is $\bm v=(L\cos\phi,-L\sin\phi,0)$. Since $\bm v\cdot\partial_{B_z}\bm v=0$, the qubit expression
$F=|\partial_{B_z}\bm v|^2+(\bm v\cdot\partial_{B_z}\bm v)^2/(1-|\bm v|^2)$ gives
\begin{eqnarray}\label{ramseyx:SQmixed}
F_{B_z}^{\rm R,deph}=L(t)^2a_t^2,
\end{eqnarray}
with the pure-state result obtained by continuity at $L=1$. Now let $C=1-2\epsilon_{\rm ro}$ describe a symmetric binary misclassification probability $\epsilon_{\rm ro}$. The effective fringe visibility is $\mathcal V(t)=C L(t)$, and
\begin{eqnarray}\label{nvsol:ramseyCFI}
&&p_0^{\rm obs}=\frac{1+\mathcal V(t)\cos\Phi}{2},\\
&&F_{\rm cl}^{\rm R}=\frac{\mathcal V(t)^2\sin^2\Phi}{1-\mathcal V(t)^2\cos^2\Phi}\,a_t^2\xrightarrow{\Phi=\pi/2}C^2L(t)^2\left(\frac{\gamma t}{\hbar}\right)^2.\nonumber
\end{eqnarray}
Thus coherence loss changes the probe QFI, while readout loss reduces the fraction extracted by this measurement. A calibrated photon-count likelihood should replace the symmetric binary model when describing actual fluorescence. The expressions above assume $L$ and $C$ are locally independent of the unknown field.

\subsection{Finite E case}

We now retain a finite, known $E$ and assume $B_x=B_y=0$ during free evolution. There is no imposed axial bias; $B_z$ is the axial field component of the stray field, and the sensitivity we evaluate locally at $B_z=0$ after differentiating. Zero applied bias does not mean that a skyrmion stray field vanishes at every scan position. The following is an exactly solvable axial benchmark, not a replacement for the three-component Hamiltonian in the spatial maps. We take $E>0$ by choosing the transverse principal axes accordingly. The Hamiltonian now reads $b=\gamma B_z$
\begin{eqnarray}\label{ramseyx:Hstrain}
H=\begin{pmatrix}
D/3+b&0&E\\
0&-2D/3&0\\
E&0&D/3-b
\end{pmatrix},
\end{eqnarray}
The state $\ket{0}$ is decoupled, while the $\ket{\pm1}$ sector is governed by
\begin{eqnarray}
&& H_\pm=\frac D3 I_2+A,\qquad A=E\sigma_x+b\sigma_z,\\
&& \sigma_x=\begin{pmatrix}0&1\\1&0\end{pmatrix},\quad
\sigma_z=\begin{pmatrix}1&0\\0&-1\end{pmatrix}.\nonumber
\label{ramseyx:block}
\end{eqnarray}
These Pauli matrices act only in the ordered basis $(\ket{+1},\ket{-1})$. Introduce the symmetric and antisymmetric states
\begin{eqnarray}\label{ramseyx:sa}
&&\ket{s}=\frac{\ket{+1}+\ket{-1}}{\sqrt2},\qquad \ket{a}=\frac{\ket{+1}-\ket{-1}}{\sqrt2},\\
&& \sigma_x\ket{s}=\ket{s},\quad \sigma_z\ket{s}=\ket{a}.\nonumber
\end{eqnarray}
The fixed input $\ket{s}$ contains double-quantum coherence between the levels with $m_s=+1$ and $m_s=-1$. Starting from optical initialization in $\ket{0}$, an $x$-polarized
microwave field can prepare $\ket{s}$ because $S_x\ket{0}=\ket{s}$. At the reference point $B_z=0$, the transition angular frequency is $(D+E)/\hbar$. A resonant rotating-frame control Hamiltonian reads
\begin{eqnarray}
H_{\rm prep}
=\frac{\hbar\Omega_{\rm prep}}2
(\ket{0}\bra{s}+\ket{s}\bra{0})
\end{eqnarray}
gives $\ket{0}\mapsto-\ii\ket{s}$ for $t_{\rm prep}=\pi/\Omega_{\rm prep}$. 
The anticommutation of $\sigma_x$ and $\sigma_z$ gives
\begin{eqnarray}
A^2=(E^2+b^2)I_2=r^2I_2,\qquad
r=\sqrt{E^2+b^2}.
\end{eqnarray}
Separating the even and odd terms in the exponential series then yields
\begin{eqnarray}\label{ramseyx:propagator}
&&U_\pm(t)=e^{-\ii Dt/(3\hbar)}\bigg[\cos\left(\frac{rt}{\hbar}\right)I_2\\
&&-\ii\frac{\sin(rt/\hbar)}r(E\sigma_x+b\sigma_z)\bigg].\nonumber
\end{eqnarray}
In this subspace $D/3$ contributes only a common phase, unlike the relative splitting $D$ in the single-quantum protocol. Acting on $\ket{s}$ and omitting that common phase gives
\begin{eqnarray}\label{nvsol:dqstate}
&&\ket{\psi_{\rm DQ}(B_z,t)}=\left(c-\ii\frac E r s_t\right)\ket{s}-\ii\frac b r s_t\ket{a},\\
&& c=\cos\left(\frac{rt}{\hbar}\right), \quad s_t=\sin\left(\frac{rt}{\hbar}\right).\nonumber
\end{eqnarray}
Normalization follows from
$c^2+(E^2+b^2)s_t^2/r^2=1$.
The scalar $s_t$ is a sine function; it is distinct from the ket $\ket{s}$. At $B_z=0$ we have $r=E$. The useful derivatives are
\begin{eqnarray}\label{ramseyx:derivatives}
&&\partial_{B_z}r=\frac{\gamma b}{r},\nonumber\\
&&\partial_{B_z}\left(\frac E r\right)=-\frac{\gamma E b}{r^3},\\
&&\partial_{B_z}\left(\frac b r\right)=\frac{\gamma E^2}{r^3}.\nonumber
\end{eqnarray}
The first two vanish at zero field, so $\partial_{B_z}c=\partial_{B_z}s_t=0$ there, whereas $\partial_{B_z}(b/r)=\gamma/E$. Writing $x=Et/\hbar$, Eq.~\eqref{nvsol:dqstate} therefore gives
\begin{eqnarray}\label{ramseyx:DQtangent}
&&\left.\ket{\partial_{B_z}\psi_{\rm DQ}}\right|_0=-\ii\frac{\gamma}{E}\sin x\,\ket{a},\\
&&\ket{\psi_{\rm DQ}(0,t)}=e^{-\ii x}\ket{s},\nonumber
\end{eqnarray}
Since $\langle s|a\rangle=0$,
\begin{eqnarray}
&&\left.\langle\partial_{B_z}\psi_{\rm DQ}|\partial_{B_z}\psi_{\rm DQ}\rangle\right|_0=\frac{\gamma^2}{E^2}\sin^2x,\\
&&\left.\langle\psi_{\rm DQ}|\partial_{B_z}\psi_{\rm DQ}\rangle\right|_0=0.\nonumber
\end{eqnarray}
The exact local QFI is consequently
\begin{eqnarray}\label{nvsol:dqQFI}
F_{B_z}^{\rm DQ}(0,t)
=\frac{4\gamma^2}{E^2}\sin^2\left(\frac{Et}{\hbar}\right).
\end{eqnarray}

\section{Zero magnetic field limit}
\label{app:zero-field-limit}

Let us consider the NV Hamiltonian
\begin{eqnarray}\label{eq:H}
&&H(\bm B)=H_0+\gamma(B_xS_x+B_yS_y+B_zS_z),\\
&& H_0=D\left(S_z^2-\frac23 I\right)+E(S_x^2-S_y^2),\nonumber
\end{eqnarray}
where the spin-one matrices are dimensionless, $D$ and $E$ have energy units, and $\gamma=g_e\mu_B$ has units of energy per tesla. Although the Zeeman contribution in Eq.~\eqref{eq:H} is zero at $\bm B=\bm0$, its derivative is
\begin{eqnarray}\label{eq:dH}
\left.\frac{\partial H}{\partial B_\alpha}\right|_{\bm B=\bm0}
=\gamma S_\alpha,\qquad \alpha=x,y,z.
\end{eqnarray}
For a nondegenerate eigenstate, in a local phase convention with $\langle\psi_k|\partial_{B_\alpha}\psi_k\rangle=0$, the perturbative derivative used in Eq.~(\ref{QFI NV 2}) becomes
\begin{eqnarray}
\left.\partial_{B_\alpha}\ket{\psi_k}\right|_{\bm B=\bm0}=\gamma\sum_{m\ne k}
\frac{\langle\psi_m(\bm0)|S_\alpha|\psi_k(\bm0)\rangle}
{\mathcal E_k(\bm0)-\mathcal E_m(\bm0)}
\ket{\psi_m(\bm0)}.
\label{eq:derivative}
\end{eqnarray}
There is no factor $B_\alpha$ multiplying this expression. The derivative vanishes only when the relevant transition matrix elements vanish. If the chosen eigenvalue is degenerate, the
nondegenerate formula requires a separate treatment. Equivalently, the derivative at the origin is defined by
\begin{eqnarray}
\left.\partial_{B_\alpha}\ket{\psi_k(\bm B)}\right|_{\bm0}=\lim_{\delta B\to0}
\frac{\ket{\psi_k(\delta B\,\bm e_\alpha)}-\ket{\psi_k(\bm0)}}{\delta B},
\end{eqnarray}
using a smooth phase convention, where $\bm e_\alpha$ is the unit
vector along component $\alpha$. This limit compares neighboring
states. It cannot be obtained by first replacing the entire
state family with its single value at $\bm B=\bm0$.

\section{Explicit ground-state calculation}
\label{app:explicit-ground-state}

For $D>|E|$, the nondegenerate ground state at zero field is $\ket{g(\bm0)}=\ket{0}$, with energy
$\mathcal E_g=-2D/3$. Define
\begin{eqnarray}
\ket{s}=\frac{\ket{+1}+\ket{-1}}{\sqrt2},\qquad
\ket{a}=\frac{\ket{+1}-\ket{-1}}{\sqrt2}.
\end{eqnarray}
These states have energies
\begin{eqnarray}
\mathcal E_s=\frac D3+E,\qquad \mathcal E_a=\frac D3-E,
\end{eqnarray}
so their energy gaps above $\ket{0}$ are $D+E$ and $D-E$. The spin-one matrix elements satisfy
\begin{equation}
S_x\ket{0}=\ket{s},\qquad
S_y\ket{0}=-i\ket{a},\qquad
S_z\ket{0}=0.
\label{eq:matrixelements}
\end{equation}
First-order perturbation theory therefore gives
\begin{eqnarray}\label{eq:ground_expansion}
\ket{g(\bm B)}=\ket{0}-\frac{\gamma B_x}{D+E}\ket{s}+\frac{i\gamma B_y}{D-E}\ket{a}
+O(|\bm B|^2).
\end{eqnarray}
The normalization correction begins at second order.
At $\bm B=\bm0$, the first-order corrections themselves vanish,
but their slopes remain nonzero:
\begin{eqnarray}\label{eq:ground_derivatives}
&&\left.\partial_{B_x}\ket{g}\right|_{\bm0}=-\frac{\gamma}{D+E}\ket{s},\nonumber\\
&&\left.\partial_{B_y}\ket{g}\right|_{\bm0}=\frac{i\gamma}{D-E}\ket{a},\\
&&\left.\partial_{B_z}\ket{g}\right|_{\bm0}=0.\nonumber
\end{eqnarray}
All these derivatives are orthogonal to $\ket{g(\bm0)}=\ket{0}$. Substitution into
\begin{eqnarray}
F_{B_\alpha}^{(g)}=4\left[\langle\partial_{B_\alpha}g|\partial_{B_\alpha}g\rangle-
|\langle g|\partial_{B_\alpha}g\rangle|^2\right].
\end{eqnarray}
Then gives
\begin{eqnarray}\label{eq:zero_field_QFI}
&&F_{B_x}^{(g)}(\bm0)=\frac{4\gamma^2}{(D+E)^2},\nonumber\\
&&F_{B_y}^{(g)}(\bm0)=\frac{4\gamma^2}{(D-E)^2},\\
&&F_{B_z}^{(g)}(\bm0)=0.\nonumber
\end{eqnarray}
These QFIs have units $\mathrm{T^{-2}}$. The nonzero transverse values follow from the mixing caused by an infinitesimal transverse field. An infinitesimal axial field does not mix $\ket{0}$ with the other states, explaining the zero longitudinal value.

\bibliographystyle{apsrev4-2}
\bibliography{references}

@article{PhysRevB.94.104410,
  title = {Thermally induced magnonic spin current, thermomagnonic torques, and domain-wall dynamics in the presence of Dzyaloshinskii-Moriya interaction},
  author = {Wang, X.-G. and Chotorlishvili, L. and Guo, G.-H. and Sukhov, A. and Dugaev, V. and Barna{\ifmmode \acute{s}\else \'{s}\fi{}}, J. and Berakdar, J.},
  journal = {Phys. Rev. B},
  volume = {94},
  issue = {10},
  pages = {104410},
  numpages = {11},
  year = {2016},
  month = {Sep},
  publisher = {American Physical Society},
  doi = {10.1103/PhysRevB.94.104410},
  url = {https://link.aps.org/doi/10.1103/PhysRevB.94.104410}
}

@article{wang2003epitaxial,
  title={Epitaxial BiFeO3 multiferroic thin film heterostructures},
  author={Wang, JBNJ and Neaton, JB and Zheng, H and Nagarajan, V and Ogale, SB and Liu, B and Viehland, D and Vaithyanathan, Venu and Schlom, DG and Waghmare, UV and others},
  journal={science},
  volume={299},
  number={5613},
  pages={1719--1722},
  year={2003},
  publisher={American Association for the Advancement of Science}
}

@article{cheong2007multiferroics,
  title={Multiferroics: a magnetic twist for ferroelectricity},
  author={Cheong, Sang-Wook and Mostovoy, Maxim},
  journal={Nature materials},
  volume={6},
  number={1},
  pages={13--20},
  year={2007},
  publisher={Nature Publishing Group UK, London}
}

@article{PhysRevLett.96.067601,
  title = {Ferroelectricity in Spiral Magnets},
  author = {Mostovoy, Maxim},
  journal = {Phys. Rev. Lett.},
  volume = {96},
  issue = {6},
  pages = {067601},
  numpages = {4},
  year = {2006},
  month = {Feb},
  publisher = {American Physical Society},
  doi = {10.1103/PhysRevLett.96.067601},
  url = {https://link.aps.org/doi/10.1103/PhysRevLett.96.067601}
}

@article{Doherty2013,
  author  = {Doherty, Marcus W. and Manson, Neil B. and Delaney, Paul and Jelezko, Fedor and Wrachtrup, J{\"o}rg and Hollenberg, Lloyd C. L.},
  title   = {The nitrogen-vacancy colour centre in diamond},
  journal = {Physics Reports},
  volume  = {528},
  number  = {1},
  pages   = {1--45},
  year    = {2013},
  doi     = {10.1016/j.physrep.2013.02.001}
}

@article{Rondin2014,
  author  = {Rondin, L. and Tetienne, J.-P. and Hingant, T. and Roch, J.-F. and Maletinsky, P. and Jacques, V.},
  title   = {Magnetometry with nitrogen-vacancy defects in diamond},
  journal = {Reports on Progress in Physics},
  volume  = {77},
  number  = {5},
  pages   = {056503},
  year    = {2014},
  doi     = {10.1088/0034-4885/77/5/056503}
}

@article{Taylor2008,
  author  = {Taylor, J. M. and Cappellaro, P. and Childress, L. and Jiang, L. and Budker, D. and Hemmer, P. R. and Yacoby, A. and Walsworth, R. and Lukin, M. D.},
  title   = {High-sensitivity diamond magnetometer with nanoscale resolution},
  journal = {Nature Physics},
  volume  = {4},
  pages   = {810--816},
  year    = {2008},
  doi     = {10.1038/nphys1075}
}

@article{Maze2008,
  author  = {Maze, J. R. and Stanwix, P. L. and Hodges, J. S. and Hong, S. and Taylor, J. M. and Cappellaro, P. and Jiang, L. and Gurudev Dutt, M. V. and Togan, E. and Zibrov, A. S. and Yacoby, A. and Walsworth, R. L. and Lukin, M. D.},
  title   = {Nanoscale magnetic sensing with an individual electronic spin in diamond},
  journal = {Nature},
  volume  = {455},
  pages   = {644--647},
  year    = {2008},
  doi     = {10.1038/nature07279}
}

@article{Balasubramanian2008,
  author  = {Balasubramanian, Gopalakrishnan and Chan, I. Y. and Kolesov, Roman and Al-Hmoud, Mohannad and Tisler, Julia and Shin, Chang and Kim, Changdong and Wojcik, Aleksander and Hemmer, Philip R. and Krueger, Anke and Hanke, Tobias and Leitenstorfer, Alfred and Bratschitsch, Rudolf and Jelezko, Fedor and Wrachtrup, J{\"o}rg},
  title   = {Nanoscale imaging magnetometry with diamond spins under ambient conditions},
  journal = {Nature},
  volume  = {455},
  pages   = {648--651},
  year    = {2008},
  doi     = {10.1038/nature07278}
}

@article{Degen2017,
  author  = {Degen, C. L. and Reinhard, F. and Cappellaro, P.},
  title   = {Quantum sensing},
  journal = {Reviews of Modern Physics},
  volume  = {89},
  pages   = {035002},
  year    = {2017},
  doi     = {10.1103/RevModPhys.89.035002}
}

@article{Braunstein1994,
  author  = {Braunstein, Samuel L. and Caves, Carlton M.},
  title   = {Statistical distance and the geometry of quantum states},
  journal = {Physical Review Letters},
  volume  = {72},
  pages   = {3439--3443},
  year    = {1994},
  doi     = {10.1103/PhysRevLett.72.3439}
}

@article{Paris2009,
  author  = {Paris, Matteo G. A.},
  title   = {Quantum estimation for quantum technology},
  journal = {International Journal of Quantum Information},
  volume  = {7},
  number  = {supp01},
  pages   = {125--137},
  year    = {2009},
  doi     = {10.1142/S0219749909004839}
}

@article{Giovannetti2011,
  author  = {Giovannetti, Vittorio and Lloyd, Seth and Maccone, Lorenzo},
  title   = {Advances in quantum metrology},
  journal = {Nature Photonics},
  volume  = {5},
  pages   = {222--229},
  year    = {2011},
  doi     = {10.1038/nphoton.2011.35}
}

@article{Liu2020,
  author  = {Liu, Jing and Yuan, Haidong and Lu, Xiao-Ming and Wang, Xiaoguang},
  title   = {Quantum {F}isher information matrix and multiparameter estimation},
  journal = {Journal of Physics A: Mathematical and Theoretical},
  volume  = {53},
  number  = {2},
  pages   = {023001},
  year    = {2020},
  doi     = {10.1088/1751-8121/ab5d4d}
}

@article{Bogdanov1989,
  author  = {Bogdanov, A. N. and Yablonskii, D. A.},
  title   = {Thermodynamically stable ``vortices'' in magnetically ordered crystals. {T}he mixed state of magnets},
  journal = {Soviet Physics JETP},
  volume  = {68},
  number  = {1},
  pages   = {101--103},
  year    = {1989}
}

@article{Muhlbauer2009,
  author  = {M{\"u}hlbauer, S. and Binz, B. and Jonietz, F. and Pfleiderer, C. and Rosch, A. and Neubauer, A. and Georgii, R. and B{\"o}ni, P.},
  title   = {Skyrmion lattice in a chiral magnet},
  journal = {Science},
  volume  = {323},
  number  = {5916},
  pages   = {915--919},
  year    = {2009},
  doi     = {10.1126/science.1166767}
}

@article{Yu2010,
  author  = {Yu, X. Z. and Onose, Y. and Kanazawa, N. and Park, J. H. and Han, J. H. and Matsui, Y. and Nagaosa, N. and Tokura, Y.},
  title   = {Real-space observation of a two-dimensional skyrmion crystal},
  journal = {Nature},
  volume  = {465},
  pages   = {901--904},
  year    = {2010},
  doi     = {10.1038/nature09124}
}

@article{Nagaosa2013,
  author  = {Nagaosa, Naoto and Tokura, Yoshinori},
  title   = {Topological properties and dynamics of magnetic skyrmions},
  journal = {Nature Nanotechnology},
  volume  = {8},
  pages   = {899--911},
  year    = {2013},
  doi     = {10.1038/nnano.2013.243}
}

@article{Fert2013,
  author  = {Fert, Albert and Cros, Vincent and Sampaio, Jo{\~a}o},
  title   = {Skyrmions on the track},
  journal = {Nature Nanotechnology},
  volume  = {8},
  pages   = {152--156},
  year    = {2013},
  doi     = {10.1038/nnano.2013.29}
}

@article{Dovzhenko2018,
  author  = {Dovzhenko, Y. and Casola, F. and Schlotter, S. and Zhou, T. X. and B{\"u}ttner, F. and Walsworth, R. L. and Beach, G. S. D. and Yacoby, A.},
  title   = {Magnetostatic twists in room-temperature skyrmions explored by nitrogen-vacancy center spin texture reconstruction},
  journal = {Nature Communications},
  volume  = {9},
  pages   = {2712},
  year    = {2018},
  doi     = {10.1038/s41467-018-05158-9}
}

@article{Gross2017,
  author  = {Gross, I. and Akhtar, W. and Garcia, V. and Mart{\'i}nez, L. J. and Chouaieb, S. and Garcia, K. and Carr{\'e}t{\'e}ro, C. and Barth{\'e}l{\'e}my, A. and Appel, P. and Maletinsky, P. and Kim, J.-V. and Chauleau, J. Y. and Jaouen, N. and Viret, M. and Bibes, M. and Fusil, S. and Jacques, V.},
  title   = {Real-space imaging of non-collinear antiferromagnetic order with a single-spin magnetometer},
  journal = {Nature},
  volume  = {549},
  pages   = {252--256},
  year    = {2017},
  doi     = {10.1038/nature23656}
}

@article{PhysRevB.85.205203,
  title = {Theory of the ground-state spin of the NV${}^{\ensuremath{-}}$ center in diamond},
  author = {Doherty, M. W. and Dolde, F. and Fedder, H. and Jelezko, F. and Wrachtrup, J. and Manson, N. B. and Hollenberg, L. C. L.},
  journal = {Phys. Rev. B},
  volume = {85},
  issue = {20},
  pages = {205203},
  numpages = {21},
  year = {2012},
  month = {May},
  publisher = {American Physical Society},
  doi = {10.1103/PhysRevB.85.205203},
  url = {https://link.aps.org/doi/10.1103/PhysRevB.85.205203}
}

@article{Zhang2016,
  author  = {Zhang, Xichao and Zhou, Yan and Ezawa, Motohiko},
  title   = {Magnetic bilayer-skyrmions without skyrmion Hall effect},
  journal = {Nature Communications},
  volume  = {7},
  number  = {1},
  pages   = {10293},
  year    = {2016},
  doi     = {10.1038/ncomms10293}
}

@Article{Sampaio2013,
author={Sampaio, J.
and Cros, V.
and Rohart, S.
and Thiaville, A.
and Fert, A.},
title={Nucleation, stability and current-induced motion of isolated magnetic skyrmions in nanostructures},
journal={Nat. Nanotechnol.},
year={2013},
month={Nov},
day={01},
volume={8},
number={11},
pages={839-844},
issn={1748-3395},
doi={10.1038/nnano.2013.210},
url={https://doi.org/10.1038/nnano.2013.210}
}

@article{Zhang_PRB_2016,
  title = {Thermally stable magnetic skyrmions in multilayer synthetic antiferromagnetic racetracks},
  author = {Zhang, Xichao and Ezawa, Motohiko and Zhou, Yan},
  journal = {Phys. Rev. B},
  volume = {94},
  issue = {6},
  pages = {064406},
  numpages = {11},
  year = {2016},
  month = {Aug},
  publisher = {American Physical Society},
  doi = {10.1103/PhysRevB.94.064406},
  url = {https://link.aps.org/doi/10.1103/PhysRevB.94.064406}
}

@Article{Moreels2026,
author={Moreels, Lars
and Lateur, Ian
and De Gusem, Diego
and Mulkers, Jeroen
and Maes, Jonathan
and Milo{\v{s}}evi{\'{c}}, Milorad V.
and Leliaert, Jonathan
and Van Waeyenberge, Bartel},
title={mumax+: extensible GPU-accelerated micromagnetics and beyond},
journal={npj Computational Materials},
year={2026},
month={Feb},
day={05},
volume={12},
number={1},
pages={71},
issn={2057-3960},
doi={10.1038/s41524-025-01893-y},
url={https://doi.org/10.1038/s41524-025-01893-y}
}

@article{Rohart2013,
  title     = {Skyrmion confinement in ultrathin film nanostructures in the presence of Dzyaloshinskii-Moriya interaction},
  author    = {Rohart, S. and Thiaville, A.},
  journal   = {Phys. Rev. B},
  volume    = {88},
  issue     = {18},
  pages     = {184422},
  year      = {2013},
  doi       = {10.1103/PhysRevB.88.184422}
}

@misc{Bratchenko2026,
  author = {Bratchenko, Mykhailo and Hlushchenko, Anton and
            Iemini, Fernando and Chechkin, Aleksei and
            Klos, Jaroslaw and Tretiakov, Oleg and
            Mishra, Sunil and Giorgadze, G. and
            Sinner, Andreas and Chotorlishvili, Levan},
  title = {Probing the Stray Fields of Magnetic Skyrmions with NV-Center Sensors},
  year = {2026},
  howpublished = {Zenodo},
  doi = {10.5281/zenodo.25042630},
  url = {https://doi.org/10.5281/zenodo.25042630}
}

@article{Goebel2021,
  author  = {Göbel, Börge and Mertig, Ingrid and Tretiakov, Oleg A.},
  title   = {Beyond skyrmions: Review and perspectives of alternative magnetic quasiparticles},
  journal = {Physics Reports},
  volume  = {895},
  pages   = {1--28},
  year    = {2021},
  doi     = {10.1016/j.physrep.2020.10.001}
}

@article{Petrovic2025,
  author  = {Petrović, Alexander P. and Psaroudaki, Christina and Fischer, Peter and Garst, Markus and Panagopoulos, Christos},
  title   = {Colloquium: Quantum properties and functionalities of magnetic skyrmions},
  journal = {Reviews of Modern Physics},
  volume  = {97},
  number  = {3},
  pages   = {031001},
  year    = {2025},
  doi     = {10.1103/RevModPhys.97.031001}
}

@article{Kravchuk2018,
  author  = {Kravchuk, Volodymyr P. and Sheka, Denis D. and
             R{\"o}{\ss}ler, Ulrich K. and van den Brink, Jeroen and
             Gaididei, Yuri},
  title   = {Spin eigenmodes of magnetic skyrmions and the problem
             of the effective skyrmion mass},
  journal = {Physical Review B},
  volume  = {97},
  number  = {6},
  pages   = {064403},
  year    = {2018},
  doi     = {10.1103/PhysRevB.97.064403}
}

@article{Jenkins2019,
  author  = {Jenkins, Alec and Pelliccione, Matthew and Yu, Guoqiang and
             Ma, Xin and Li, Xiaoqin and Wang, Kang L. and
             Bleszynski Jayich, Ania C.},
  title   = {Single-spin sensing of domain-wall structure and dynamics
             in a thin-film skyrmion host},
  journal = {Physical Review Materials},
  volume  = {3},
  number  = {8},
  pages   = {083801},
  year    = {2019},
  doi     = {10.1103/PhysRevMaterials.3.083801}
}

@article{Tomasello2018,
  author  = {Tomasello, Riccardo and Guslienko, Konstantin Y. and
             Ricci, Marco and Giordano, Antonio and Barker, Joseph and
             Carpentieri, Mario and Finocchio, Giovanni},
  title   = {Origin of temperature and field dependence of magnetic
             skyrmion size in ultrathin nanodots},
  journal = {Physical Review B},
  volume  = {97},
  number  = {6},
  pages   = {060402},
  year    = {2018},
  doi     = {10.1103/PhysRevB.97.060402}
}

@article{Finco2021,
  author  = {Finco, Aurore and Haykal, Angela and Tanos, Rana and
             Fabre, Florentin and Chouaieb, Saddem and Akhtar, Waseem and
             Robert-Philip, Isabelle and Legrand, William and
             Ajejas, Fernando and Bouzehouane, Karim and Reyren, Nicolas and
             Devolder, Thibaut and Adam, Jean-Paul and Kim, Joo-Von and
             Cros, Vincent and others},
  title   = {Imaging non-collinear antiferromagnetic textures via
             single spin relaxometry},
  journal = {Nature Communications},
  volume  = {12},
  pages   = {767},
  year    = {2021},
  doi     = {10.1038/s41467-021-20995-x}
}

@article{Je2020,
  author  = {Je, Soong-Geun and Han, Hee-Sung and Kim, Se Kwon and
             Montoya, Sergio A. and Chao, Weilun and Hong, Ik-Sun and
             Fullerton, Eric E. and Lee, Ki-Suk and Lee, Kyung-Jin and
             Im, Mi-Young and Hong, Jung-Il},
  title   = {Direct Demonstration of Topological Stability of Magnetic
             Skyrmions via Topology Manipulation},
  journal = {ACS Nano},
  volume  = {14},
  number  = {3},
  pages   = {3251--3258},
  year    = {2020},
  doi     = {10.1021/acsnano.9b08699}
}

@article{Navas2019,
  author  = {Navas, D. and Verba, R. V. and Hierro-Rodriguez, A. and
             Bunyaev, S. A. and Zhou, X. and Adeyeye, A. O. and
             Dobrovolskiy, O. V. and Ivanov, B. A. and Guslienko, K. Y. and
             Kakazei, G. N.},
  title   = {Route to form skyrmions in soft magnetic films},
  journal = {APL Materials},
  volume  = {7},
  number  = {8},
  pages   = {081114},
  year    = {2019},
  doi     = {10.1063/1.5093371}
}

\end{document}